\documentclass[twocolumn,tighten]{aastex702}
\usepackage{amsmath}
\usepackage{amssymb}
\usepackage{bm}
\usepackage{graphicx}
\graphicspath{{./}}
\newcommand{\GaiaTube}{\textup{\textsc{GaiaTube}}}
\newcommand{\TGV}{\operatorname{TGV}^2}

\shorttitle{\GaiaTube{}: Sub-Arcsecond 2D Optical Imaging from Gaia 1D Scans}
\shortauthors{Mao}

\begin{document}
\renewcommand{\dbltopfraction}{0.94}
\renewcommand{\textfraction}{0.06}
\renewcommand{\dblfloatpagefraction}{0.60}

\title{Sub-Arcsecond 2D Optical Imaging and Host-Deblended Light Curves of Quasars from \textit{Gaia} DR4 1D Scans}

\author[0009-0006-0889-3132]{Shunyuan Mao}
\affiliation{National Radio Astronomy Observatory, 520 Edgemont Road, Charlottesville, VA 22903, USA}
\affiliation{NSF-Simons AI Institute for Cosmic Origins, Austin, TX 78712, USA}
\email{shunyuanm@gmail.com}
\correspondingauthor{Shunyuan Mao}
\makeatletter\ifdefined\@@email\def\@@email{shunyuanm@gmail.com}\fi\makeatother

\begin{abstract}
Sub-arcsecond optical structure around active galactic nuclei---stellar cusps, narrow-line gas, dual or lensed companions, and jet knots---blends with accretion-disk light in ground-based surveys, biasing single-source astrometry and diluting nuclear variability. \textit{Gaia} Data Release 4 publishes 66 months of all-sky scans, yet onboard across-scan binning at $G \gtrsim 13$ restricts nearly all quasars to one-dimensional along-scan profiles without official two-dimensional maps. We present \GaiaTube{}, a purely optical forward-modeling framework that calibrates an 18-channel empirical line-spread function from nearby stars, locates the point nucleus across multi-angle scans, projects out per-transit flares via a rank-1 Schur complement, and reconstructs non-parametric two-dimensional surrounding emission alongside host-deblended light curves and directional $3\sigma$ contrast bounds. We test \GaiaTube{} on 240 quasars ($13.67 \le G \le 19.80$) from the third International Celestial Reference Frame---40 point-like controls and 200 radio--optical offset quasars---withholding very long baseline interferometry (VLBI) coordinates as a post-fit benchmark; all 40 controls remain unresolved ($0.0\%$ null-trial false-positive rate). Blind optical nuclei match \textit{Gaia} global astrometry to $0.093\,\mathrm{mas}$ across 185 unresolved quasars and unsaturated modern-camera \textit{Hubble Space Telescope} positions ($N = 5$) to $3.6\,\mathrm{mas}$ (median), while host-deblended light curves track Zwicky Transient Facility flares ($0.964$ median correlation), eliminate precession dropouts, and diagnose outer-window scan-angle modulation. Referencing optical reconstructions to VLBI separates the 200 offset quasars into 145 displaced unresolved nuclei ($72.5\%$, aligned within $30^\circ$ of parsec-scale radio jets in $83.4\%$ of cases) and 55 resolved sub-arcsecond systems ($27.5\%$), establishing all-sky deblending infrastructure for \textit{Gaia}, Rubin, and Roman surveys.
\end{abstract}


\section{Introduction}
\label{sec:intro}

Over the coming decade, time-domain and wide-field optical surveys led by the Vera C.\ Rubin Observatory Legacy Survey of Space and Time \citep[LSST;][]{Ivezic2019} and the Nancy Grace Roman Space Telescope \citep{Spergel2015,Akeson2019} will monitor millions of active galactic nuclei (AGNs) for accretion-disk reverberation, changing-look state transitions, sub-kiloparsec dual supermassive black holes \citep{Hwang2020,Chen2022}, and strongly lensed quasars \citep{Lemon2023}. Under $0.\!\!''7\text{--}1.\!\!''5$ ground-based seeing, however, point-like continuum light from the unresolved accretion disk blends continuously with sub-arcsecond ($0.\!\!''05\text{--}1''$) optical emission from circumnuclear stellar cusps, dust-bounded ionization cones, optical synchrotron knots, or close companions. Left unmodeled, stationary off-nuclear emission pulls single-source photocenters, mimics variability-induced astrometric jitter, and damps measured fractional flare amplitudes. Archival \textit{Hubble Space Telescope} (\textit{HST}) imaging resolves this sub-arcsecond regime for only a sparse, inhomogeneously targeted fraction of quasars, whereas upcoming space imagers such as Roman cover dedicated survey footprints rather than the entire sky.

\textit{Gaia} Data Release 4 \citep[DR4;][]{GaiaMission2016,GaiaDR4_2026} offers an all-sky space-optical complement down to $G \approx 20.7$ by publishing 66 months of focal-plane time-series readouts (\texttt{gaiadr4.epoch\_image}, reference epoch J2017.5). Downlink bandwidth nevertheless imposes a sharp dimensional bottleneck \citep{Fabricius2016,Rowell2021}. Routine two-dimensional (2D) Astrometric Field (AF) pixel windows are transmitted only for bright transits near $G \lesssim 13$. For sources at $G \gtrsim 13$, onboard software sums 12 across-scan (AC) pixels ($176.8\,\mathrm{mas\,pix^{-1}}$, forming a $2.\!\!''12$ aperture) before transmission and downlinks only one-dimensional (1D) along-scan (AL) electron-count profiles sampled at $58.933\,\mathrm{mas\,pix^{-1}}$. Because the official \textit{Gaia} DR4 diffuse-light pipeline requires 2D windows to stack point-spread-function (PSF) residuals \citep{Harrison2026_diffuse}, nearly the entire extragalactic quasar population lacks official 2D \textit{Gaia} imaging.

Even so, 1D AL profiles encode 2D sky structure because \textit{Gaia}'s precessing spin axis sweeps each source across dozens of sky position angles over 66 months, collecting directional projections analogous to a sparse Radon transform \citep{Harrison2011}. Recent DR4 studies have leveraged 1D scans to decompose stellar binaries \citep{Shahaf2026}, search for discrete point companions with \texttt{SEAPipe} \citep{Harrison2026_seapipe}, and fit parametric S\'ersic models to low-redshift ($z < 0.4$) quasar hosts \citep{Ducourant2026}. Extending 1D space tomography to non-parametric sub-arcsecond 2D imaging and host-deblended photometry of variable quasars at arbitrary redshift, however, confronts four coupled physical obstacles. First, stochastic nuclear flares violate static Radon tomography: subtracting a time-averaged core leaves per-transit flux residuals that back-project across the $2.\!\!''12$ AC strip into bright streaks perpendicular to individual scans. Second, \textit{Gaia}'s scanning law leaves azimuthal missing wedges up to $\sim 90^\circ$ wide, along which unconstrained inversion amplifies directional artifacts. Third, unbinned single-CCD readouts experience cosmic-ray hits reaching $10^4\times$ faint quasar count rates alongside focal-plane line-spread variations across two fields of view and nine AF detector strips. Fourth, and most fundamentally, within a single $58.9\,\mathrm{mas}$ AL pixel, a sub-pixel shift of an unresolved point core is nearly degenerate with one-sided circumnuclear emission.

Breaking this sub-pixel core--host degeneracy directly tests the physical origin of milliarcsecond radio--optical positional offsets in the third International Celestial Reference Frame \citep[ICRF3;][]{Charlot2020}. Cross-matching \textit{Gaia} against sub-milliarcsecond very long baseline interferometry (VLBI) catalogs shows that $10\%\text{--}20\%$ of optically bright AGNs lie $1\text{--}100\,\mathrm{mas}$ ($>3\sigma$) from their radio cores \citep{Kovalev2017,Petrov2019,Lindegren2021,Lambert2021,GaiaCRF3_2022,Hernandez2026,Xu2026_crf,Wu2026_stability}. Time-averaged catalog coordinates and 1D epoch centroids \citep{Liao2026} cannot distinguish two competing explanations: an optically unresolved accretion disk or inner optical jet displaced along a parsec-scale radio outflow \citep{Plavin2019,Popkov2025}, versus sub-arcsecond host-galaxy or narrow-line structure pulling a blended optical photocenter.

Here we introduce \GaiaTube{}, a purely optical, double-precision convex forward-modeling framework that reconstructs sub-arcsecond 2D surrounding emission, directional $3\sigma$ contrast bounds, and host-deblended nuclear light curves from \textit{Gaia} DR4 1D scans and nearby field stars alone. We evaluate \GaiaTube{} on a two-arm testbed of 240 official-map-blank ICRF3 quasars ($13.67 \le G \le 19.80$), withholding VLBI positions and jet directions entirely as an external post-fit benchmark. Section~\ref{sec:data} describes the \textit{Gaia} DR4 1D scan data, raw forward-model signatures, and sample construction. Section~\ref{sec:method} formulates empirical 18-channel line-spread calibration, blind nuclear localization, rank-1 Schur nuclear projection, convex 2D reconstruction---explicitly contrasted with greedy interferometric CLEAN deconvolution \citep{Hogbom1974}---and missing-wedge $3\sigma$ contrast certification. Section~\ref{sec:internal} presents controlled 2D-to-1D collapse and synthetic injection--recovery benchmarks, null-trial false-positive rates, parametric cross-validation, and pure-optical morphological classification. Section~\ref{sec:validation} validates blind nuclear astrometry, 2D morphology, and deblended light curves against star-tied archival \textit{HST} and Sloan Digital Sky Survey (SDSS) frames and Zwicky Transient Facility (ZTF) monitoring. Section~\ref{sec:discussion} examines the physical drivers of radio--optical offsets, survey infrastructure for Rubin/LSST and Roman, and methodological scope boundaries, and Section~\ref{sec:conclusions} summarizes our conclusions.

\section{\textit{Gaia} DR4 1D Scan Data and the 240-Quasar Testbed}
\label{sec:data}

Separating a variable optical nucleus from stationary surrounding emission relies on a simple geometric invariant: as \textit{Gaia} scans a target across diverse sky position angles $\theta_k$ (measured East of North), an unresolved point source reproduces the calibrated 1D instrumental line-spread profile at every orientation, whereas off-nuclear structure broadens or skews the 1D profile as a function of $\theta_k$. Every calibration, astrometric fit, 2D reconstruction, light curve, and morphological class in this paper derives exclusively from \textit{Gaia} DR4 optical data; VLBI coordinates enter only during initial sample construction and final post-fit astrophysical comparison.

\subsection{Focal-Plane 1D Windows and Raw Multi-Angle Scan Signatures}
\label{subsec:raw_scans}

To establish an external sub-milliarcsecond benchmark that remains completely blind to our optical solver, we cross-match all 4,536 ICRF3 S/X ($2.3/8.4\,\mathrm{GHz}$) radio sources \citep{Charlot2020} against \textit{Gaia} DR4 \citep{GaiaDR4_2026} through the official \texttt{gaiadr4.gaia\_crf4\_external\_names} table. This cross-match yields 3,384 optical counterparts with published \texttt{gaiadr4.epoch\_image} time series. During each focal-plane transit $k \in \{1,\dots,K\}$, a source crosses nine AF CCD strips (AF1--AF9) in either Field of View (FoV) 1 or FoV 2 over $\sim 40\,\mathrm{s}$ in time-delayed integration (TDI) mode ($4.4\,\mathrm{s}$ maximum integration per CCD, shortened only when bright-star TDI gates activate; \citealt{Fabricius2016,Rowell2021}).

At $G > 13$, onboard windowing assigns transits to two 1D window classes: Window Class 1 ($13 < G < 16$) downlinks 18 AL samples on AF2--AF9 and 12 on AF1 ($1.\!\!''06$ and $0.\!\!''71$ AL extent at $58.933\,\mathrm{mas\,pix^{-1}}$), while Window Class 2 ($G > 16$) downlinks 12 AL samples on AF2--AF9 and 6 on AF1 ($0.\!\!''71$ and $0.\!\!''35$ AL extent), each summed onboard across 12 AC pixels ($2.\!\!''12$ full AC width, with exact per-sample AC truncation geometry recorded in the \texttt{shape\_af} bitmask). Consequently, 3,382 of the 3,384 ICRF3 counterparts ($99.94\%$) have no official DR4 2D PSF-subtracted residual map \citep{Harrison2026_diffuse}; only \object{3C 273} ($G = 12.87$) and \object[ICRF J072153.4+712036]{0716+714} (mean $G = 13.52$, crossing $G < 13$ during bright flares) trigger routine 2D windows.

\begin{figure*}[t!]
\centering
\includegraphics[width=0.84\textwidth]{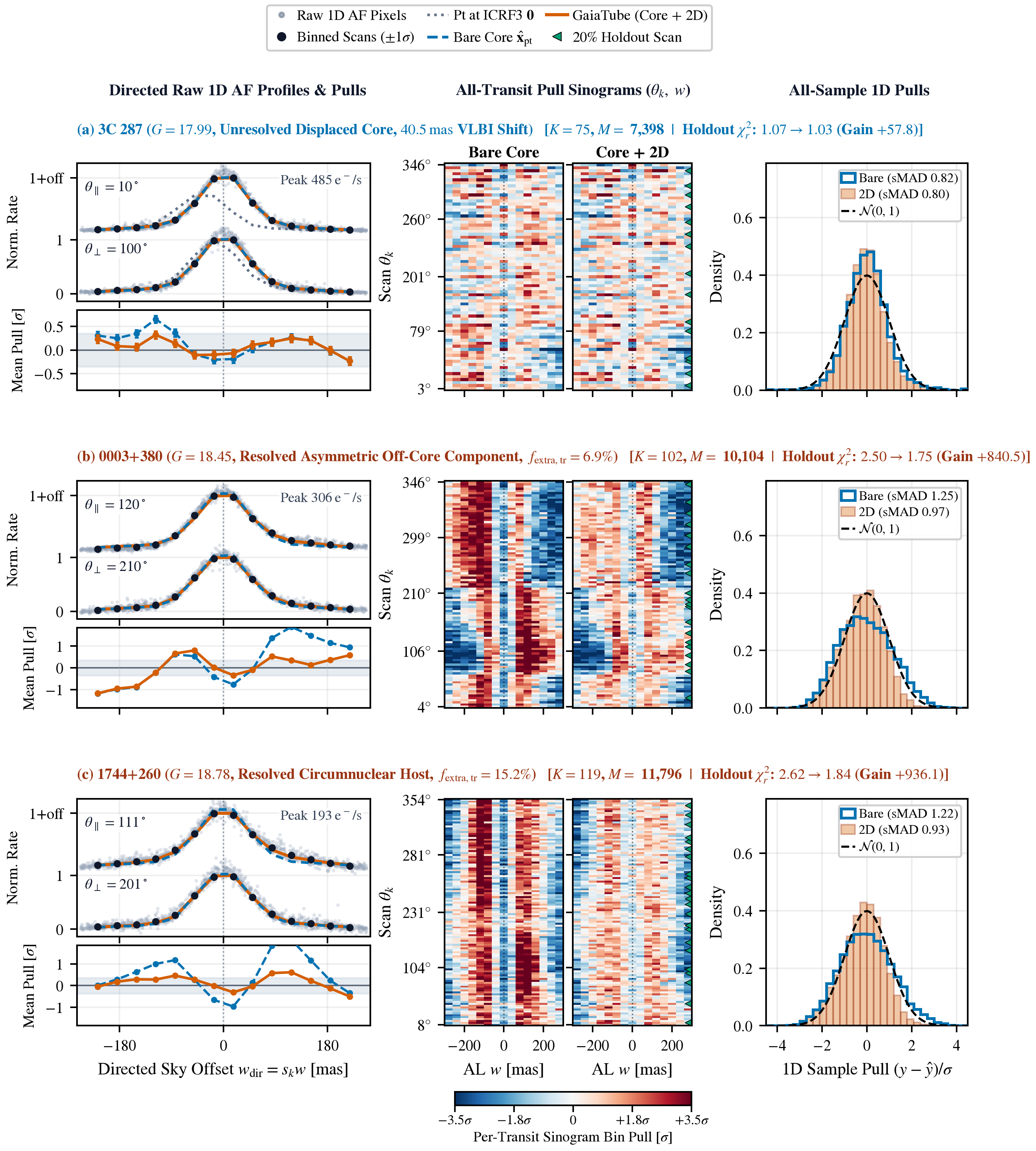}
\caption{Raw \textit{Gaia} DR4 1D AF electron-rate diagnostics across three official-map-blank, \textit{HST}-benchmarked ICRF3 archetypes. Left: sky-directed 1D AL count-rate profiles ($w_{\mathrm{dir}} = s_k w$ with $s_k = \operatorname{sign}[\cos(\theta_k - \theta_0)]$ preserving parity across antiparallel scans; gray dots: raw AF pixels; black circles: $\pm 1\sigma$ binned scans; vertical dotted line: $w_{\mathrm{dir}} = 0$) and mean pull residuals along representative parallel ($\theta_\parallel$, shifted vertically) and orthogonal ($\theta_\perp$) scan sectors, comparing a point model locked to ICRF3 $\bm{0}$ (gray dotted), a bare point core at our blind optical nucleus $\hat{\bm{x}}_{\mathrm{pt}}$ (blue dashed), and \GaiaTube{} Core $+$ 2D (vermilion solid). Middle: all-transit $(\theta_k, w)$ pull sinograms (green right-edge triangles flag $20\%$ held-out test scans). Right: all-sample 1D pull distributions $(y - \hat{y})/\sigma$ versus unit Gaussian $\mathcal{N}(0, 1)$ for (a) unresolved displaced core 3C 287 ($G = 17.99$, $40.5\,\mathrm{mas}$ shift), (b) asymmetric off-core component 0003+380 ($G = 18.45$), and (c) resolved circumnuclear host 1744+260 ($G = 18.78$).}
\label{fig:raw1d}
\end{figure*}

Figure~\ref{fig:raw1d} illustrates directly in raw 1D AF electron-rate profiles, all-transit $(\theta_k, w)$ pull sinograms, and sample pull distributions how three \textit{HST}-benchmarked morphologies imprint distinct directional signatures across scan angle $\theta_k$. Because \textit{Gaia} scans a given sky axis in opposite directions half a year apart ($\theta_k$ and $\theta_k + 180^\circ$), folding transits naively by $\theta_k \bmod 180^\circ$ without reversing the AL coordinate sign would average $+w$ with $-w$ and turn an asymmetric shift into an artificial symmetric bump. Defining the sky-directed AL coordinate $w_{\mathrm{dir}} = s_k w$ with $s_k = \operatorname{sign}[\cos(\theta_k - \theta_0)]$ relative to sector center $\theta_0$ preserves true sky parity across antiparallel scans:
\begin{enumerate}
\item \textit{Displaced unresolved nucleus} (\object{3C 287}, $G = 17.99$, $K = 75$, $7{,}398$ AF samples; Figure~\ref{fig:raw1d}(a)): Locking a point source to the external ICRF3 origin $\bm{0}$ produces clear lateral profile shifts along north-northeast scans ($\theta_\parallel = 10^\circ$) where the $40.5\,\mathrm{mas}$ ($0.69\,\mathrm{pix}$) optical--radio offset projects onto the scan vector, while orthogonal scans ($\theta_\perp = 100^\circ$) show minimal displacement. Moving a bare point LSF to our purely optical blind nucleus $\hat{\bm{x}}_{\mathrm{pt}}$ overlaps the full 2D forward model and leaves unstructured white-noise sinograms across all $75$ transits (pull scaled MAD $0.82$ versus $0.80$; held-out $\chi^2_r: 1.07 \to 1.03$).
\item \textit{Localized asymmetric off-core component} (\object[ICRF J000557.1+382015]{0003+380}, $G = 18.45$, $K = 102$, $10{,}104$ AF samples; Figure~\ref{fig:raw1d}(b)): Along $\theta_\parallel = 120^\circ$ scans, raw counts exceed the centered bare core selectively in the $+w_{\mathrm{dir}}$ wing ($>+1\sigma$ mean pull and coherent red/blue sinogram bands), whereas orthogonal $\theta_\perp = 210^\circ$ scans integrate that off-nuclear component across the $2.\!\!''12$ AC strip onto $w_{\mathrm{dir}} \approx 0$. Modeling 2D off-core emission ($f_{\mathrm{extra,tr}} = 6.9\%$) clears the sinogram streaks and compresses all-sample pull dispersion from $1.25$ to $0.97$ (held-out $\chi^2_r: 2.50 \to 1.75$, gain $+840.5$).
\item \textit{Extended circumnuclear host galaxy} (\object[ICRF J174648.2+260320]{1744+260}, $G = 18.78$, $K = 119$, $11{,}796$ AF samples; Figure~\ref{fig:raw1d}(c)): Extended host light elevates outer AL wings across both $\theta_\parallel = 111^\circ$ and $\theta_\perp = 201^\circ$, forcing bare-core fits to over-subtract $w = 0$ (producing a dark blue central trough flanked by red positive wing bands across the entire bare-core sinogram). Reconstructing the 2D host ($f_{\mathrm{extra,tr}} = 15.2\%$) removes the central trough across all $119$ transits and reduces pull dispersion from $1.22$ to $0.93$ (held-out $\chi^2_r: 2.62 \to 1.84$, gain $+936.1$; an even stronger wing excess characterizes nearby host \object{NGC 1052} at $f_{\mathrm{extra,tr}} = 39.2\%$).
\end{enumerate}

\subsection{Two-Arm Pure-Optical Testbed Construction}
\label{subsec:sample}

For sample construction and external post-fit evaluation only, we define the J2017.5 catalog radio--optical offset $\Delta\bm{x}_{\mathrm{cat}} \equiv \bm{x}_{\mathrm{DR4}} - \bm{x}_{\mathrm{ICRF3}} = (\Delta\alpha^*_{\mathrm{cat}}, \Delta\delta_{\mathrm{cat}})$, where $\Delta\alpha^* \equiv \Delta\alpha\cos\delta$ points East, $\Delta\delta$ points North, $\sigma_{\mathrm{off}}$ denotes the covariance-weighted 2D offset significance, and $\bm{0} \equiv \bm{x}_{\mathrm{ICRF3}}$ defines the tangent-plane reference origin. Restricting the 3,382 official-map-blank counterparts to $13.05 \le G \le 19.80$ with well-populated transit bundles leaves 2,422 sources, from which we draw a two-arm optical testbed of 240 quasars ($18{,}028$ valid AF transits in total). Both arms apply a first-pass $\ge 12^\circ$ pairwise sky-separation filter before rank-filling to ensure all-sky coverage across \textit{Gaia} scanning-law regimes.

First, to empirically bound chromatic LSF wing residuals between broad-line quasar spectra and field-star calibrators on real data, we identify 54 ICRF3 Defining sources satisfying $G \le 19.65$, renormalized unit weight error $|\mathrm{RUWE} - 1| \le 0.08$, $\|\Delta\bm{x}_{\mathrm{cat}}\| \le 0.35\,\mathrm{mas}$, $\sigma_{\mathrm{off}} \le 1.65$, and catalog astrometric excess noise $\le 0.20\,\mathrm{mas}$. Ranking by radio--optical alignment and RUWE proximity to unity selects 40 point-like controls ($13.67 \le G \le 19.65$, $K = 42\text{--}163$ transits).

Second, to test sub-pixel core--host separation across radio-displaced AGNs, we identify 249 official-map-blank counterparts with $1.5 \le \|\Delta\bm{x}_{\mathrm{cat}}\| \le 400\,\mathrm{mas}$ and $\sigma_{\mathrm{off}} \ge 3.5$. Among these, 228 ($91.6\%$) possess published parsec-scale VLBI jet position angles with uncertainty $\le 22^\circ$ in \citet{Plavin2022} (held strictly blind during all optical processing; even if all 21 unmeasured weak-jet candidates were resolved hosts, the unresolved majority across all offset ICRF3 quasars would shift by $\lesssim 6$ percentage points). Ranking these 228 sources by optical photon signal-to-noise times $\sigma_{\mathrm{off}}$ selects 200 radio-offset quasars ($15.19 \le G \le 19.80$, $K = 16\text{--}197$ transits; Table~\ref{tab:catalog}). In Section~\ref{subsec:classification}, an unequal-weight inverse-photon-priority bootstrap explicitly verifies that ranking by optical photon signal-to-noise does not skew our inferred population fractions across magnitude.

\begin{deluxetable*}{llcccccccccc}
\tabletypesize{\scriptsize}
\setlength{\tabcolsep}{1.9pt}
\tablecaption{\GaiaTube{} Sub-Arcsecond Optical Morphology Catalog of 240 ICRF3 Quasars\label{tab:catalog}}
\tablehead{
\colhead{Sample} & \colhead{ICRF3 Name} & \colhead{Alias / IERS} & \colhead{$G$} & \colhead{$K$} & \colhead{$\|\hat{\bm{x}}_{\mathrm{pt}} - \bm{x}_{\mathrm{DR4}}\|$} & \colhead{$\hat{\bm{x}}_{\mathrm{pt}} - \bm{x}_{\mathrm{ICRF3}}$} & \colhead{$\Delta\chi^2_{\mathrm{struct}}/s_{\mathrm{eff,test}}^2$} & \colhead{$f_{\mathrm{extra,tr}}$} & \colhead{$\Delta G_{3\sigma}$} & \colhead{Ext.} & \colhead{Opt.\ Class} \\
\colhead{} & \colhead{} & \colhead{} & \colhead{(mag)} & \colhead{} & \colhead{(mas)} & \colhead{(mas)} & \colhead{} & \colhead{(\%)} & \colhead{(mag)} & \colhead{Data} & \colhead{}
}
\startdata
Control & J215852.0$-$301332 & \object[PKS 2155-304]{PKS 2155$-$304} & 13.67 & 64 & 0.12 & $(-0.1,+0.0)$ & $+0.0$ & 0.0 & 5.29 & \nodata & Unresolved \\
Control & J021046.2$-$510101 & 0208$-$512 & 16.60 & 93 & 0.19 & $(-0.1,-0.1)$ & $+132.6$ & 3.3 & 4.66 & H & Unresolved \\
Offset & J133108.2+303032 & 3C 286 & 17.27 & 107 & 0.07 & $(+3.2,+2.7)$ & $+0.0$ & 0.0 & 4.59 & H,S,Z & Unresolved \\
Offset & J080757.5+043234 & 0805+046 & 18.19 & 62 & 0.13 & $(-4.2,+3.6)$ & $-3.4$ & 0.8 & 4.18 & H,S,Z & Unresolved \\
Offset & J133037.6+250910 & 3C 287 & 17.99 & 75 & 0.07 & $(+7.3,+39.8)$ & $+57.8$ & 1.0 & 4.15 & H,S,Z & Unresolved \\
Offset & J043236.5+413828 & 0429+415 (3C 119) & 19.67 & 31 & 0.33 & $(+30.3,+25.1)$ & $+0.0$ & 0.0 & 2.24 & H,Z & Unresolved \\
Offset & J143539.9$-$041455 & 1433$-$040 & 16.61 & 49 & 0.10 & $(+81.3,+31.4)$ & $+0.0$ & 0.0 & 3.90 & Z & Unresolved \\
Offset & J022311.4+425931 & 0220+427 (3C 66A) & 19.38 & 101 & 0.17 & $(+2.8,+2.0)$ & $-72.7$ & 36.9 & 1.64 & Z & Unresolved \\
Offset & J000557.1+382015 & 0003+380 & 18.45 & 102 & 0.20 & $(+5.3,-4.6)$ & $+840.5$ & 6.9 & 2.81 & H,Z & Resolved \\
Offset & J174648.2+260320 & 1744+260 & 18.78 & 119 & 0.86 & $(+3.7,-2.7)$ & $+936.1$ & 15.2 & 2.58 & H,S,Z & Resolved \\
Offset & J001937.7+295601 & NGC 76 & 18.39 & 32 & 2.90 & $(-8.6,-0.6)$ & $+300.5$ & 54.9 & 1.62 & S,Z & Resolved \\
Offset & J024104.7$-$081520 & NGC 1052 & 17.30 & 38 & 0.85 & $(+16.1,-7.5)$ & $+186.1$ & 39.2 & 1.69 & H,S,Z & Resolved (1) \\
Offset & J095533.1+690355 & M81* & 15.19 & 93 & 0.23 & $(+2.1,+0.4)$ & $+385.0$ & 31.8 & 2.56 & H,Z & Resolved (8) \\
\enddata
\tablecomments{Table~\ref{tab:catalog} is published in its entirety in machine-readable format (\texttt{table1\_icrf3\_gaiatube\_240.mrt}), comprising 40 \texttt{Control} and 200 \texttt{Offset} quasars. Columns list valid AF transits $K$, pure-optical 2D separation $\|\hat{\bm{x}}_{\mathrm{pt}} - \bm{x}_{\mathrm{DR4}}\|$ from official \textit{Gaia} DR4 coordinates, post-fit $(\Delta\alpha^*, \Delta\delta)$ offset $\hat{\bm{x}}_{\mathrm{pt}} - \bm{x}_{\mathrm{ICRF3}}$ from VLBI (rounded from full precision to $0.1\,\mathrm{mas}$ here and $0.01\,\mathrm{mas}$ in the MRT), noise-scaled held-out gain over a bare point core, paired training-split off-core flux fraction $f_{\mathrm{extra,tr}}$, and worst-sector $0.\!\!''12\text{--}0.\!\!''56$ $3\sigma$ bound $\Delta G_{3\sigma}$. ``Ext.\ Data'' flags archival \textit{HST} (H; 48/240), SDSS DR18 (S; 100/240), and ZTF DR22 (Z; 198/240). Pure-optical classes: \texttt{Unresolved} ($N=185$: 40 controls + 145 offset quasars; MRT code \texttt{U}) and \texttt{Resolved} ($N=55$, $N_{3\sigma}$ in parentheses when $\ge 1$; MRT code \texttt{R}).}
\end{deluxetable*}

\section{Pure-Optical Tomographic Forward Modeling and Uncertainty Bounds}
\label{sec:method}

\GaiaTube{} solves the inverse problem from raw 1D AF electron counts in four deterministic double-precision (\texttt{FP64}) stages governed by a single frozen configuration across all 240 quasars (Table~\ref{tab:config}): empirical 18-channel LSF self-calibration from nearby stars, blind pure-optical nuclear localization, rank-1 Schur-complement projection of per-transit nuclear flares, and dual-channel convex 2D reconstruction paired with directional $3\sigma$ missing-wedge bounds.

\subsection{18-Channel Empirical LSF Calibration and Leave-One-Star-Out Variance Floor}
\label{subsec:lsf}

Analytical optical PSF approximations cannot capture subtle charge-transfer inefficiency, TDI gate shifts, and optical aberrations across \textit{Gaia}'s twin telescopes. For each quasar, we query five isolated field stars within $\lesssim 1.\!\!^\circ3$ satisfying $|\mathrm{RUWE} - 1| \le 0.06$, matched to the target's window class (at $G \le 18.2$, avoiding photon-starved $G > 18.5$ calibrators) and $G_{\mathrm{BP}} - G_{\mathrm{RP}}$ color. From these stars' AF readouts, we jointly fit a non-negative uniform $C^2$ cubic B-spline 1D LSF $\mathcal{L}_{f,c}(w)$ (normalized to unit integral in $58.933\,\mathrm{mas}$ AL-pixel units) and multiplicative relative throughput $g_{f,c}$ across all $2\text{ FoVs} \times 9\text{ AF strips} = 18$ detector channels, falling back to FoV-pooled coefficients only for channels with sparse stellar sampling \citep{Rowell2021}. Two-dimensional stellar calibrator windows and 7 of 9 rare gated 2D quasar transits in our 240-source sample are summed across scan into 1D so target and calibrator share identical AC windowing; the remaining 2 gated 2D transits accompanied by 2D calibrators are modeled natively in 2D.

\begin{figure*}[t!]
\centering
\includegraphics[width=0.95\textwidth]{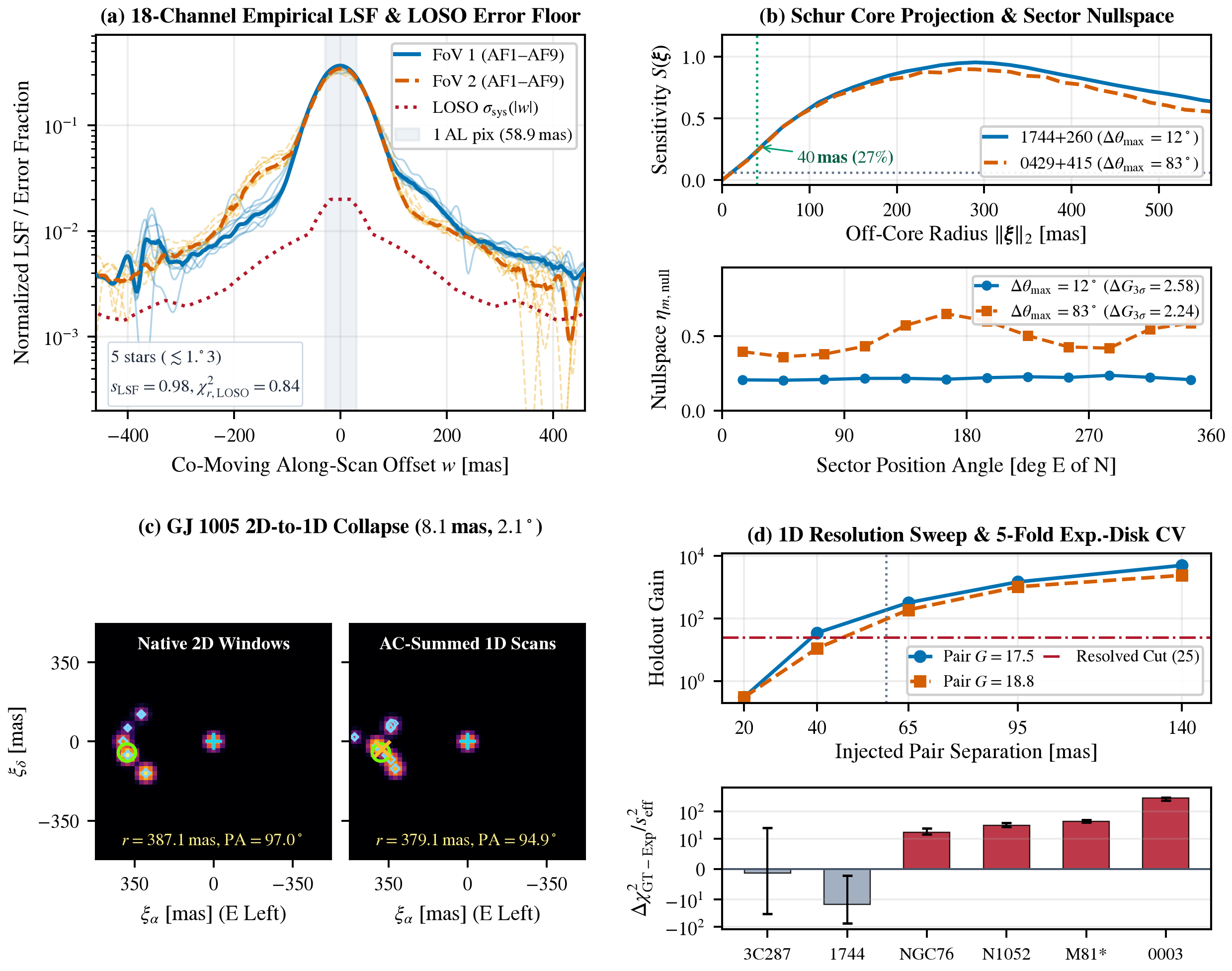}
\caption{Algorithmic calibration, coronagraphic Schur projection, and controlled spatial-resolution benchmarks. (a) Empirical 18-channel cubic B-spline 1D LSF profiles across FoV 1 (blue solid) and FoV 2 (orange dashed) alongside the 16-bin leave-one-star-out fractional systematic error floor $\sigma_{\mathrm{sys}}(|w|)$ (crimson dotted; Eq.~\ref{eq:variance}) for the 5-star calibrator cohort of 3C 287; shading marks one $58.9\,\mathrm{mas}$ AL pixel. (b) Top: azimuthally medianed Schur-projected off-axis sensitivity $S(\bm{\xi}) = \sqrt{H_{\bm{\xi},\bm{\xi}}/h_{00}}$ climbing past $25\%$ ($S \approx 0.27$) by $\|\bm{\xi}\|_2 \approx 40\,\mathrm{mas}$ and $50\%$ by $\approx 80\,\mathrm{mas}$ for well-sampled 1744+260 ($\Delta\theta_{\max}=12^\circ$) and sparse 0429+415 ($\Delta\theta_{\max}=83^\circ$; horizontal dotted line marks active footprint cutoff $S_{\min}=0.06$). Bottom: corresponding $30^\circ$-sector missing-wedge nullspace fraction $\eta_{m,\mathrm{null}}$. (c) Real-photon onboard 2D-to-1D collapse test across 16 apastron transits of close binary GJ 1005 ($G=12.12$), recovering companion separation within $8.1\,\mathrm{mas}$ and position angle within $2.\!\!^\circ1$ of native 2D windows (rendered with a $40\,\mathrm{mas}$-FWHM synthesized restoring beam; cyan plus: primary; green circle and amber cross: native-2D and 1D-recovered secondary centroids). (d) Top: synthetic 1D pair-separation sweep resolving $40\,\mathrm{mas}$ ($0.68\,\mathrm{pix}$) pairs at $G=17.5$ and $65\,\mathrm{mas}$ ($1.10\,\mathrm{pix}$) pairs at $G=18.8$ (vertical dotted line: $1\,\mathrm{AL\,pix} = 58.9\,\mathrm{mas}$). Bottom: 5-fold cross-validated scaled gain of non-parametric 2D tomography over a 4-parameter exponential disk (medians and min--max ranges).}
\label{fig:benchmarks}
\end{figure*}

Before inversion, single-CCD cosmic-ray hits within each $40\,\mathrm{s}$ AF1--AF9 crossing are masked when an individual CCD residual exceeds $8\sigma$ above both the intra-transit scaled median absolute deviation ($1.4826\,\mathrm{med}|\delta r|$) and nominal Poisson-plus-readout noise floored at a $15\%$ flat-field uncertainty. To propagate empirical LSF uncertainty into the quasar likelihood without hand-tuned error inflation, we evaluate leave-one-star-out (LOSO) fractional residuals $\sigma_{\mathrm{sys}}(|w|)$ across 16 radial $|w|$ bins alongside an outer-wing ($|w| \ge 430\,\mathrm{mas}$) LOSO pull scale $s_{\mathrm{LSF}}$ among the five calibrator stars (Figure~\ref{fig:benchmarks}(a)). For valid sample $i \in \{1,\dots,m_k\}$ on transit $k$ at co-moving AL offset $w_{k,i}$ and window-integrated core electron expectation $\hat{N}_{\mathrm{win},k,i}$, the total sample variance and diagonal precision matrix are
\begin{align}
\sigma_{k,i}^2 &= s_{\mathrm{LSF}}^2\,\sigma_{\mathrm{phot},k,i}^2 + \left[\hat{N}_{\mathrm{win},k,i}\,\sigma_{\mathrm{sys}}\!\left(|w_{k,i}|\right)\right]^2, \nonumber \\
W_k &= \operatorname{diag}\!\left(\sigma_{k,1}^{-2},\dots,\sigma_{k,m_k}^{-2}\right),
\label{eq:variance}
\end{align}
where $\sigma_{\mathrm{phot},k,i}^2$ combines bias-subtracted Poisson electron variance and Proximity Electronics Module (PEM) readout noise, and $\sigma_{\mathrm{sys}}(|w|)$ prevents percent-level stellar LSF wing scatter on bright targets from masquerading as resolved circumnuclear light.

\subsection{Blind Nuclear Localization and Co-Moving Sky-to-Scan Forward Operator}
\label{subsec:forward}

We locate the time-averaged optical nucleus $\hat{\bm{x}}_{\mathrm{pt}}$ from \textit{Gaia} 1D scans alone---without referencing VLBI or \textit{Gaia} catalog coordinates---by fitting a variable point source across all $K$ transits on a stationary J2017.5 tangent plane (after standard \textit{Gaia} annual-aberration and gravitational light-deflection transformations, with zero parallax and proper motion for extragalactic quasars) via Huber-weighted 1D scan centroids refined by Nelder--Mead $\chi^2$ minimization under zero per-transit attitude jitter. Enforcing zero jitter during global nuclear localization prevents per-transit offsets from absorbing a genuine sky displacement. Holding $\hat{\bm{x}}_{\mathrm{pt}}$ fixed thereafter, we pre-fit small maximum-a-posteriori per-transit AL attitude jitter $\delta w_k$ ($3.5\,\mathrm{mas}$ Gaussian prior, capped at $\pm 4.5\,\mathrm{mas}$) and linear $40\,\mathrm{s}$ attitude-rate drift $\dot{w}_k$ across AF1--AF9 ($0.5\,\mathrm{mas\,CCD^{-1}}$ prior, capped at $\pm 1.2\,\mathrm{mas\,CCD^{-1}}$), leaving $N_{\mathrm{dof}} = \sum_{k=1}^K \max(m_k - 3, 0)$ effective data degrees of freedom. Because $\delta w_k \le \pm 4.5\,\mathrm{mas}$ ($0.076\,\mathrm{AL\,pix}$) perturbs only the local derivative $\partial_w\mathcal{L}$ of the inner core rather than multi-pixel LSF wings, and because stationary sky structure projects identically onto AF1--AF9 whereas spacecraft rate drift evolves linearly with strip index $c \in \{1,\dots,9\}$, neither per-transit nuisance term absorbs resolved off-core morphology.

Centering a $96 \times 96$ tangent-plane sky grid ($\Delta x = 20\,\mathrm{mas}$, $1.\!\!''92 \times 1.\!\!''92$ field) at $\bm{\xi} \equiv \bm{x} - \hat{\bm{x}}_{\mathrm{pt}} = (\xi_\alpha, \xi_\delta) = \bm{0}$, a sky offset $\bm{\xi}$ projects onto transit $k$ (FoV $f_k$, strip $c$, scan position angle $\theta_k$ East of North) at co-moving AL and AC coordinates
\begin{align}
w_k(\bm{\xi}, c) &= \xi_\alpha \sin\theta_k + \xi_\delta \cos\theta_k + \delta w_k + (c - 5)\,\dot{w}_k, \nonumber \\
z_k(\bm{\xi}) &= -\xi_\alpha \cos\theta_k + \xi_\delta \sin\theta_k.
\label{eq:coords}
\end{align}
Modeling the sky as a variable point nucleus of flux rate $F_0(t_k) \ge 0$ ($\mathrm{e^-\,s^{-1}}$) at $\bm{\xi} = \bm{0}$ plus static surrounding surface brightness $I_{\mathrm{extra}}(\bm{\xi}) \ge 0$ ($\mathrm{e^-\,s^{-1}\,arcsec^{-2}}$), the net electron-count vector $\bm{y}_k \in \mathbb{R}^{m_k}$ satisfies
\begin{align}
\bm{y}_k &= F_0(t_k)\,\bm{\psi}_k(\bm{0}) + A_k I_{\mathrm{extra}} + \bm{\varepsilon}_k, \nonumber \\
(A_k I_{\mathrm{extra}})_{c,j} &= \tau_{k,c}\,g_{f_k,c}\sum_{\bm{\xi}} I_{\mathrm{extra}}(\bm{\xi})\,\Delta x^2 \nonumber \\
&\,\times \Pi_{\mathrm{AC},k,c,j}\!\left[z_k(\bm{\xi})\right]\mathcal{L}_{f_k,c}\!\left[w_{k,c,j} - w_k(\bm{\xi},c)\right],
\label{eq:forward}
\end{align}
where $\bm{\varepsilon}_k \sim \mathcal{N}(\bm{0}, W_k^{-1})$, $\tau_{k,c}$ is the gated TDI exposure time, $\bm{\psi}_k(\bm{0})$ is the unit-flux nuclear template evaluated at $\bm{\xi} = \bm{0}$, and $\Pi_{\mathrm{AC},k,c,j}(z) \in [0, 1]$ is the analytical error-function AC strip acceptance obtained by convolving the sample's onboard \texttt{shape\_af} top-hat AC window boundaries with \textit{Gaia}'s $\sigma_{\mathrm{AC}} = 115\,\mathrm{mas}$ effective across-scan PSF width. Our matrix-free \texttt{FP64} operator implements $A_k$ and its exact algebraic transpose $A_k^\top$ via precomputed bilinear scan-plane splatting, satisfying $|\langle A I, \bm{y}\rangle - \langle I, A^\top \bm{y}\rangle| < 10^{-14}\,\|A I\|_2\,\|\bm{y}\|_2$.

\subsection{Rank-1 Schur Nuclear Projection and Deblended Light-Curve Recovery}
\label{subsec:schur}

Fitting $I_{\mathrm{extra}}(\bm{\xi})$ around a time-averaged nuclear flux would project single-epoch accretion-disk flares across the $2.\!\!''12$ AC strip into spurious streaks orthogonal to $\theta_k$. Because $F_0(t_k)$ enters Equation~(\ref{eq:forward}) linearly on each transit, profiling $F_0(t_k)$ out analytically yields a rank-1 Schur-complement precision matrix $W_{\mathrm{proj},k}$, a flare-invariant projected misfit $\chi^2_{\mathrm{proj}}(I_{\mathrm{extra}})$, and---once $I_{\mathrm{extra}}^*$ is reconstructed---the host-deblended nuclear light curve $F_0^*(t_k) \pm \sigma_{F_0}(t_k)$:
\begin{align}
W_{\mathrm{proj},k} &= W_k - \frac{W_k\bm{\psi}_k\bm{\psi}_k^\top W_k}{\bm{\psi}_k^\top W_k \bm{\psi}_k}, \nonumber \\
\chi^2_{\mathrm{proj}}(I) &= \sum_{k=1}^K (\bm{y}_k - A_k I)^\top W_{\mathrm{proj},k}(\bm{y}_k - A_k I), \nonumber \\
F_0^*(t_k) &= \max\!\left[0,\, \frac{\bm{\psi}_k^\top W_k(\bm{y}_k - A_k I_{\mathrm{extra}}^*)}{\bm{\psi}_k^\top W_k \bm{\psi}_k}\right], \nonumber \\
\sigma_{F_0}(t_k) &= \left(\bm{\psi}_k^\top W_k \bm{\psi}_k\right)^{-1/2},
\label{eq:schur}
\end{align}
where $\bm{\psi}_k \equiv \bm{\psi}_k(\bm{0})$ and $W_k$ already incorporates the photon-plus-LOSO variance of Equation~(\ref{eq:variance}).

Geometrically, $W_{\mathrm{proj},k}\bm{\psi}_k = \bm{0}$ acts as a mathematical coronagraph: the projected normal operator $H = \sum_{k=1}^K A_k^\top W_{\mathrm{proj},k} A_k$ and back-projected data vector $\bm{b} = \sum_{k=1}^K A_k^\top W_{\mathrm{proj},k}\bm{y}_k$ annihilate the central pixel to machine precision ($H\delta_{\bm{0}} = \bm{0}$, $\langle\delta_{\bm{0}}, \bm{b}\rangle = 0$). Normalizing the diagonal curvature of $H$ (which scales as $\Delta x^4$ in surface-brightness units) to its interior off-axis peak $h_{00} \equiv H_{\bm{\xi}_{\mathrm{pk}}, \bm{\xi}_{\mathrm{pk}}}$ defines the dimensionless off-axis sensitivity profile $S(\bm{\xi}) \equiv \sqrt{H_{\bm{\xi},\bm{\xi}}/h_{00}} \in [0, 1]$ plotted in Figure~\ref{fig:benchmarks}(b). Sensitivity vanishes at $\bm{\xi} = \bm{0}$, climbs past $25\%$ ($S \approx 0.27$) by $\|\bm{\xi}\|_2 \approx 40\,\mathrm{mas}$ ($0.68$ AL pix) and $50\%$ by $\approx 80\,\mathrm{mas}$ ($1.36$ AL pix) regardless of azimuthal gap width, and gradually tapers near the AL window boundary. Relative to the unprojected curvature $(A^\top W A)_{\bm{\xi},\bm{\xi}}$, this central coronagraphic blind hole reaches $50\%$ power throughput near $\|\bm{\xi}\|_2 \approx 76\,\mathrm{mas}$: centrally concentrated continuous hosts therefore have their inner minor-axis light absorbed into the constant pedestal of $F_0^*(t_k)$---making $f_{\mathrm{extra}}$ a conservative lower bound and leaving protruding major-axis ends as symmetric off-core lobes rather than physical central cavities---whereas localized outer companions reconstruct strictly one-sided. Across all $18{,}028$ transits of our 240 quasars, the unconstrained linear numerator of $F_0^*(t_k)$ in Equation~(\ref{eq:schur}) is strictly positive on $18{,}024$ transits ($99.98\%$), confirming negligible over-subtraction by $I_{\mathrm{extra}}^*$.

\subsection{Convex 2D Reconstruction and Distinction from Interferometric CLEAN}
\label{subsec:solver}

With $\hat{\bm{x}}_{\mathrm{pt}}$ and the calibrated 18-channel LSF fixed, reconstructing $I_{\mathrm{extra}}(\bm{\xi})$ is a convex optimization problem on the active off-core footprint $\Omega_{\mathrm{foot}} = \{\bm{\xi} \neq \bm{0} : S(\bm{\xi}) \ge 0.06\}$. To capture both unresolved secondary knots or companions and smooth host galaxies without parametric shape assumptions, we decompose $I_{\mathrm{extra}} = I_p + \mathcal{K}_0\tilde{I}_e$ into a non-negative point-measure channel $I_p(\bm{\xi}) \ge 0$ and a non-negative diffuse latent field $\tilde{I}_e(\bm{\xi}) \ge 0$ convolved with a self-adjoint sub-diffraction Gaussian synthesis kernel $\mathcal{K}_0$ of standard deviation $\sigma_0 = 0.24\,(2 u_{\max})^{-1} = 14.14\,\mathrm{mas}$ ($0.24$ AL pix at \textit{Gaia}'s effective AL diffraction cutoff $u_{\max} = 8.484\,\mathrm{arcsec}^{-1}$). Following coarse $48 \times 48$ initialization, we solve on the $96 \times 96$ grid:
\begin{align}
\min_{\substack{I_p,\, \tilde{I}_e \ge 0 \\ \operatorname{supp}(I_p, \tilde{I}_e) \subseteq \Omega_{\mathrm{foot}}}} \; &
\frac{1}{2}\chi^2_{\mathrm{proj}}\!\left(I_p + \mathcal{K}_0\tilde{I}_e\right)
+ \|\bm{\lambda}_p \odot I_p\|_1 \nonumber \\
& + \TGV_{\bm{\lambda}_e}(\tilde{I}_e)
+ \sum_{s=1}^{J+1} \|\bm{\lambda}_{w,s} \odot \mathcal{W}_s\tilde{I}_e\|_1 \nonumber \\
& + \varepsilon_{\mathrm{tie}}\|\bm{\lambda}_p \odot \tilde{I}_e\|_1.
\label{eq:convex}
\end{align}
Here $\TGV_{\bm{\lambda}_e}(u) = \min_{\bm{v}} [\|\bm{\lambda}_{e,1}\odot(\nabla u - \bm{v})\|_{2,1} + \|\bm{\lambda}_{e,0}\odot\mathcal{E}\bm{v}\|_{F,1}]$ is second-order Total Generalized Variation balancing first- and symmetrized second-order ($\mathcal{E}\bm{v}$) spatial derivatives to suppress staircasing \citep{Bredies2010}, $\{\mathcal{W}_s\}_{s=1}^{J+1}$ is an undecimated $\mathrm{B}_3$-spline Starlet decomposition \citep{Starck2007} across $J = 4$ dyadic wavelet detail scales ($20\text{--}160\,\mathrm{mas}$) plus coarse residual band $\mathcal{W}_5$, and $\varepsilon_{\mathrm{tie}} = 0.025$ breaks nullspace tie ambiguity between $I_p$ and $\tilde{I}_e$.

All regularization weights in Equation~(\ref{eq:convex}) are set analytically from $H$ without free parameters. Three matrix-free impulse and finite-difference probes of $H$ at $\bm{\xi}_{\mathrm{pk}}$ (with derivatives $\partial_a$ and footprint area $|\Omega_{\mathrm{foot}}|$ evaluated in consistent angular units) measure the $2 \times 2$ normalized residual-gradient covariance tensor $\Lambda_{2,ab} = \langle\partial_a\delta_{\bm{\xi}_{\mathrm{pk}}}, H\partial_b\delta_{\bm{\xi}_{\mathrm{pk}}}\rangle / h_{00}$ and effective number of independent resolution elements $N_{\mathrm{beam}} = |\Omega_{\mathrm{foot}}|\sqrt{\det\bm{\Lambda}_2}/(2\pi)$, from which the two-sided Adler--Taylor 2D Gaussian random-field (GRF) excursion probability \citep{AdlerTaylor2007} determines the dimensionless threshold $\tau_\alpha$ at false-alarm rate $\alpha = 0.01$:
\begin{align}
\sqrt{\frac{2}{\pi}}\,N_{\mathrm{beam}}\,\tau_\alpha e^{-\tau_\alpha^2/2}
+ \operatorname{erfc}\!\left(\frac{\tau_\alpha}{\sqrt{2}}\right) &= \alpha, \nonumber \\
\lambda_p(\bm{\xi}) &= s_{\mathrm{eff}}\,\tau_\alpha\sqrt{h_{00}}\,S(\bm{\xi}),
\label{eq:adler}
\end{align}
with $\TGV$ and Starlet tube weights scaled consistently by $S(\bm{\xi})$ and operator-probed scale norms (allowing at most a $20\%$ multi-scale diffuse tube relaxation when coherent extended residuals persist). Equation~(\ref{eq:convex}) is solved via four-stage homotopy primal--dual splitting \citep{Condat2013,Vu2013} accelerated by rank-40 Nystr\"om--Woodbury preconditioning. When the Stage-1 reduced misfit $\chi^2_{r,1} = \chi^2_{\mathrm{proj}} / N_{\mathrm{dof}}$ yields $s_{\mathrm{eff}} = \sqrt{\max(\chi^2_{r,1} - \sqrt{2/N_{\mathrm{dof}}},\, 1)} > 1.06$, all penalties scale proportionally by $s_{\mathrm{eff}}$ before Morozov-bounded Bregman debiasing restores unbiased flux contrast on the active support. Integrating the converged solution $I_{\mathrm{extra}}^* = I_p^* + \mathcal{K}_0\tilde{I}_e^*$ defines the off-core flux $F_{\mathrm{extra}} = \sum_{\bm{\xi}} I_{\mathrm{extra}}^*(\bm{\xi})\Delta x^2$ and total optical flux $F_{\mathrm{tot}} = \mathrm{med}(F_0^*) + F_{\mathrm{extra}}$.

Because optical forward modeling differs fundamentally from radio-interferometric deconvolution, we emphasize a strict methodological distinction from H\"ogbom CLEAN \citep{Hogbom1974}. \GaiaTube{} never grids 1D scans into a ``dirty image,'' never executes greedy minor-cycle peak subtraction, and never adds back an unregularized residual image after convergence. Every quantitative observable in this work---$\hat{\bm{x}}_{\mathrm{pt}}$, $F_0^*(t_k)$, $F_{\mathrm{extra}}$, cross-validation gains, and directional $3\sigma$ flux bounds---is evaluated directly on the data-domain convex forward solution $(F_0^*, I_p^*, \mathcal{K}_0\tilde{I}_e^*)$. Solely when rendering 2D maps on a finite surface-brightness color scale in Figures~\ref{fig:benchmarks}(c) and \ref{fig:hst_montage}, discrete point measures ($\mathrm{med}(F_0^*)\Delta x^{-2}\delta_{\mathrm{pix}}$ at $\bm{\xi}=\bm{0}$ and sparse $I_p^*$) are convolved post-inversion with a circular Gaussian \textit{synthesized restoring beam} $G_{\sigma_{\mathrm{disp}}}$ of standard deviation $\sigma_{\mathrm{disp}} = 17.0\,\mathrm{mas}$ ($40.0\,\mathrm{mas}$ FWHM $\approx 0.68$ AL pix), while the continuous diffuse field $\mathcal{K}_0\tilde{I}_e^*$ is displayed directly without extra smoothing:
\begin{align}
I_{\mathrm{disp}}(\bm{\xi}) &=
\left(G_{\sigma_{\mathrm{disp}}} * \left[\mathrm{med}(F_0^*)\,\Delta x^{-2}\delta_{\mathrm{pix}} + I_p^*\right]\right)(\bm{\xi}) \nonumber \\
&\quad + \left(\mathcal{K}_0\tilde{I}_e^*\right)(\bm{\xi}).
\label{eq:disp}
\end{align}
This convention keeps the post-inversion visualization synthesized restoring beam ($40.0\,\mathrm{mas}$ FWHM) distinct both from the in-solver synthesis kernel $\mathcal{K}_0$ ($\sigma_0 = 14.14\,\mathrm{mas}$) and from minor-cycle CLEAN restoration.

\begin{deluxetable*}{llcl}
\tabletypesize{\scriptsize}
\setlength{\tabcolsep}{2.3pt}
\tablecaption{Frozen \GaiaTube{} Forward-Operator and Convex-Solver Parameters Applied Identically Across All 240 Quasars\label{tab:config}}
\tablehead{
\colhead{Stage / Module} & \colhead{Parameter} & \colhead{Frozen Value} & \colhead{Physical Role in Forward Model or Convex Inversion}
}
\startdata
Empirical LSF & Field calibrator cohort & 5 stars ($\lesssim 1.\!\!^\circ3$) & $|\mathrm{RUWE}-1|\le 0.06$, matched in window class ($G \le 18.2$), $G_{\mathrm{BP}}-G_{\mathrm{RP}}$ \\
 & B-spline channels & $2 \times 9 = 18$ & Uniform $C^2$ cubic B-splines across FoV 1/2 $\times$ AF1--AF9 and $g_{f,c}$ \\
 & Cosmic-ray veto & $>8\sigma$ + $15\%$ floor & Single-CCD veto above intra-transit scaled MAD and flat-field floor \\
\hline
Forward operator & Sky grid $(N_{\mathrm{pix}}, \Delta x)$ & $96 \times 96$, $20\,\mathrm{mas}$ & $1.\!\!''92 \times 1.\!\!''92$ ($\pm 0.\!\!''96$) tangent grid centered on blind core $\hat{\bm{x}}_{\mathrm{pt}}$ \\
 & Coarse initialization grid & $48 \times 48$, $40\,\mathrm{mas}$ & Galerkin $2\times$ coarse-to-fine homotopy warm start (minimum $32 \times 32$) \\
 & AC aperture $\sigma_{\mathrm{AC}}$ & $115\,\mathrm{mas}$ & Error-function AC strip acceptance $\Pi_{\mathrm{AC}}(z)$ across $2.\!\!''12$ (\texttt{shape\_af}) \\
 & Active footprint $S_{\min}$ & $0.06$ & Off-core reconstruction domain $\Omega_{\mathrm{foot}} = \{\bm{\xi} \neq \bm{0} : S(\bm{\xi}) \ge 0.06\}$ \\
 & Transit AL priors & $3.5\,\mathrm{mas}$, $0.5\,\mathrm{mas\,CCD^{-1}}$ & MAP AL jitter $\delta w_k$ ($\le 4.5\,\mathrm{mas}$) and drift $\dot{w}_k$ ($\le 1.2\,\mathrm{mas\,CCD^{-1}}$) \\
\hline
Convex 2D solver & GRF false-alarm rate $\alpha$ & $0.01$ & Two-sided 2D Adler--Taylor excursion threshold $\tau_\alpha$ (Eq.~\ref{eq:adler}) \\
 & Synthesis kernel $\sigma_0$ & $14.14\,\mathrm{mas}$ ($0.24\,\mathrm{AL\,pix}$) & In-solver self-adjoint Gaussian $\mathcal{K}_0$ ($u_{\max} = 8.484\,\mathrm{arcsec}^{-1}$) \\
 & Starlet scales $J + 1$ & $4 + 1 = 5$ bands & Undecimated $\mathrm{B}_3$ detail scales ($20\text{--}160\,\mathrm{mas}$) + coarse band $\mathcal{W}_5$ \\
 & Tie-breaker $\varepsilon_{\mathrm{tie}}$ & $0.025$ & Break nullspace overlap between compact $I_p$ and diffuse $\tilde{I}_e$ (Eq.~\ref{eq:convex}) \\
 & Homotopy & 4 stages ($120/150$ iters) & Condat--V\~u primal--dual splitting with rank-$40$ Nystr\"om preconditioning \\
 & Noise-scale guard & $s_{\mathrm{eff}} > 1.06$ & Post-Stage-1 empirical penalty scaling + Morozov Bregman debiasing \\
\hline
Display \& UQ & Synthesized restoring beam & $\sigma_{\mathrm{disp}} = 17.0\,\mathrm{mas}$ & Post-inversion $40.0\,\mathrm{mas}$-FWHM Gaussian point rendering (Eq.~\ref{eq:disp}) \\
 & Annular $3\sigma$ sectors & 12 wedges, $0.\!\!''12\text{--}0.\!\!''56$ & $30^\circ$ PA wedges certified at $\Delta\chi^2 = (3 s_{\mathrm{eff,uq}})^2$ ($N_{3\sigma}$, $\Delta G_{3\sigma}$) \\
\enddata
\end{deluxetable*}

\subsection{Azimuthal Missing-Wedge Extremal Bounds and Directional \texorpdfstring{$3\sigma$}{3-sigma} Contrast}
\label{subsec:uq}

Across our 240 quasars, the widest azimuthal gap between consecutive folded scan angles spans $\Delta\theta_{\max} \in [7^\circ, 92^\circ]$. Along poorly sampled position angles, narrow ridge modes perpendicular to existing scans experience weak curvature in $H$, reflected by elevated sector nullspace fractions $\eta_{m,\mathrm{null}} \in [0, 1]$ (contrasting $\Delta\theta_{\max} = 12^\circ$ in 1744+260 against $\Delta\theta_{\max} = 83^\circ$ in \object[3C 119]{0429+415} in Figure~\ref{fig:benchmarks}(b)). Point estimates alone therefore understate directional uncertainty in sparse-scan sky regions.

To certify azimuthally resolved uncertainty around $\hat{\bm{x}}_{\mathrm{pt}}$, we partition the $0.\!\!''12 \le \|\bm{\xi}\|_2 \le 0.\!\!''56$ ($120\text{--}560\,\mathrm{mas}$) annulus into twelve $30^\circ$ position-angle wedges ($m = 1,\dots,12$) with integrated off-core fluxes $F_m = \langle \phi_m, I_{\mathrm{extra}}\rangle$. For each sector, we construct a conservative $3\sigma$ interval $[F_{m,\mathrm{lo}}, F_{m,\mathrm{hi}}]$ by combining range-space Tikhonov statistical variance along well-sampled scan directions with monotone regularized objective perturbations ($I_p^*$ held fixed) along missing-wedge modes. Perturbations are admitted up to a likelihood budget $\Delta\chi^2_{\mathrm{proj}} = (3 s_{\mathrm{eff,uq}})^2$ with $s_{\mathrm{eff,uq}} = \max[s_{\mathrm{eff}},\, \sqrt{\max(\chi^2_r(I_{\mathrm{extra}}^*),\, 1)}]$, setting $F_{m,\mathrm{lo}} = 0$ whenever zeroing sector $m$ remains admissible within that budget. Counting wedges with strictly positive $3\sigma$ lower bounds defines $N_{3\sigma} = \sum_{m=1}^{12} \mathbb{I}(F_{m,\mathrm{lo}} > 0)$, while the least-constrained wedge defines the worst-sector $3\sigma$ contrast bound $\Delta G_{3\sigma} = -2.5\log_{10}(\max_m F_{m,\mathrm{hi}}/F_{\mathrm{tot}})$ (an upper limit on hidden off-core emission for unresolved cores, and a detected-host-plus-$3\sigma$ ceiling for resolved hosts).

\section{Controlled Benchmarks, Internal Validation, and Pure-Optical Classification}
\label{sec:internal}

Before comparing any reconstruction to external telescopes or VLBI, we validate \GaiaTube{} internally through four purely optical tests: out-of-sample scan-angle cross-validation, real-photon onboard 2D-to-1D window collapse, synthetic 1D injection--recovery across calibrator-cohort and missing-wedge stress regimes, and consistency with official \textit{Gaia} DR4 global astrometry.

\subsection{Out-of-Sample Scan-Angle Cross-Validation Protocol}
\label{subsec:cv_protocol}

Whereas all final catalog astrometry, 2D maps, deblended light curves, and $3\sigma$ sector bounds use $100\%$ of valid AF transits, out-of-sample cross-validation tests whether reconstructed 2D surrounding structure predicts unseen scan angles better than a bare variable nucleus. Sorting each target's transits by folded scan angle $\theta_k \bmod 180^\circ$ and assigning every fifth transit to a $20\%$ held-out test split, we fit the training-split blind nucleus $\hat{\bm{x}}_{\mathrm{pt,tr}}$, 2D map $I_{\mathrm{extra,tr}}^*$, and off-core flux fraction $f_{\mathrm{extra,tr}} \equiv F_{\mathrm{extra,tr}}/F_{\mathrm{tot,tr}}$ using only the $80\%$ training scans. Holding $(\hat{\bm{x}}_{\mathrm{pt,tr}}, I_{\mathrm{extra,tr}}^*)$ fixed, we then evaluate the noise-scaled nuclear-projected held-out structural gain on the $20\%$ test scans:
\begin{equation}
\frac{\Delta\chi^2_{\mathrm{struct}}}{s_{\mathrm{eff,test}}^2}
\equiv
\frac{\chi^2_{\mathrm{test}}(0;\,\hat{\bm{x}}_{\mathrm{pt,tr}}) - \chi^2_{\mathrm{test}}(I_{\mathrm{extra,tr}}^*;\,\hat{\bm{x}}_{\mathrm{pt,tr}})}{\max\!\left[\chi^2_{r,\mathrm{test}}(I_{\mathrm{extra,tr}}^*),\, 1\right]},
\label{eq:holdout}
\end{equation}
where $\chi^2_{\mathrm{test}}$ denotes $\chi^2_{\mathrm{proj}}$ evaluated on the held-out test transits. Positive values confirm that 2D off-core emission inferred from training orientations predicts raw electron counts along withheld orientations, whereas noisy overfitting yields negative gains.

\subsection{Real-Photon 2D-to-1D Collapse and Synthetic Injection--Recovery Benchmarks}
\label{subsec:injections}

To test 1D tomographic inversion on real space-borne \textit{Gaia} photons with known 2D ground truth, we analyze 16 apastron transits ($2014.84\text{--}2015.49$) of the bright close M-dwarf binary \object{GJ 1005} ($G = 12.12$), which downlinks native 2D Window Class 0 frames (Figure~\ref{fig:benchmarks}(c); Table~\ref{tab:benchmarks}). Reconstructing native 2D windows under co-moving primary registration (which absorbs annual parallax and orbital motion across the $0.65\,\mathrm{yr}$ window) locates the secondary at separation $r = 387.1\,\mathrm{mas}$ and $\mathrm{PA} = 97.\!\!^\circ0$ ($100\,\mathrm{mas}$-aperture centroid around the outer peak). Artificially summing those exact same 2D windows across scan into 1D Window Class 2 strips and running our 1D solver recovers $r = 379.1\,\mathrm{mas}$ and $\mathrm{PA} = 94.\!\!^\circ9$---reproducing native 2D space imaging to $8.1\,\mathrm{mas}$ ($0.14$ AL pix) in separation and $2.\!\!^\circ1$ in position angle despite discarding all across-scan pixel resolution.

\begin{deluxetable*}{llccccc}
\tabletypesize{\scriptsize}
\setlength{\tabcolsep}{1.9pt}
\tablecaption{Controlled 2D-to-1D Collapse, Synthetic 1D Injection--Recovery, and 5-Fold Exponential-Disk Cross-Validation Benchmarks\label{tab:benchmarks}}
\tablehead{
\colhead{Benchmark Suite} & \colhead{Regime / Target} & \colhead{$G$} & \colhead{Trials /} & \colhead{Core Error or} & \colhead{\texttt{Resolved} Rate or} & \colhead{Median Scaled Gain} \\
\colhead{} & \colhead{} & \colhead{(mag)} & \colhead{Splits} & \colhead{Geometry Offset} & \colhead{Null FPR ($N_{3\sigma}\!\ge\!1$)} & \colhead{or $\Delta\chi^2_{\mathrm{GT-Exp}}/s_{\mathrm{eff}}^2$}
}
\startdata
\multicolumn{7}{c}{\textit{Panel A: Real-Photon DR4 Onboard 2D-to-1D Window Collapse ($16$ Apastron Transits, $2014.84\text{--}2015.49$)}} \\
GJ 1005 binary & Native 2D vs.\ AC-summed 1D & 12.12 & 16 & $\Delta r = 8.1\,\mathrm{mas}$, $\Delta\mathrm{PA} = 2.\!\!^\circ1$ & Companion recovered & $379.1$ vs.\ $387.1\,\mathrm{mas}$ \\
\hline
\multicolumn{7}{c}{\textit{Panel B: Synthetic 1D Resolution Sweep \& Calibrator-Cohort Ablation ($48$ Trials + $24$ Adversarial Stress Trials)}} \\
WC2 5-star base & Single core ($15\text{--}70\,\mathrm{mas}$ shift) & $17.5, 18.8$ & 12 & $0.86\,\mathrm{mas}$ ($0.69\text{--}1.03$) & $0/12$ null FPR ($0/12$) & $+0.0$ \\
WC2 5-star pair & Sep.\ $20\,\mathrm{mas}$ ($0.34\,\mathrm{AL\,pix}$) & $17.5, 18.8$ & 4 & Inner core limit & $0/4$ \texttt{Resolved} & $+0.0$ \\
WC2 5-star pair & Sep.\ $40\,\mathrm{mas}$ ($0.68\,\mathrm{AL\,pix}$) & $17.5$ & 2 & Super-resolved & $2/2$ \texttt{Resolved} & $+34.6$ ($f_{\mathrm{extra,tr}}=6.5\%$) \\
WC2 5-star pair & Sep.\ $40\,\mathrm{mas}$ ($0.68\,\mathrm{AL\,pix}$) & $18.8$ & 2 & Photon-limited & $0/2$ \texttt{Resolved} & $+11.0$ ($f_{\mathrm{extra,tr}}=1.8\%$) \\
WC2 5-star pair & Sep.\ $65\text{--}140\,\mathrm{mas}$ ($1.1\text{--}2.4\,\mathrm{pix}$) & $17.5, 18.8$ & 12 & All pairs resolved & $12/12$ \texttt{Resolved} & $+188.4$ to $+5{,}002.7$ \\
WC1 2-vs-3 star\tablenotemark{a} & Single core (no $15\%$ floor) & $15.5$ & 6 & $0.34\,\mathrm{mas}$ med & $3/6$ null FPR ($0/6$) & $+52.7$ \\
WC1 2-vs-3 star\tablenotemark{a} & Pair sep.\ $20\text{--}140\,\mathrm{mas}$ & $15.5$ & 10 & Bright-limit ablation & $10/10$ \texttt{Resolved} & $+199.0$ to $+1{,}962.5$ \\
5-star stress\tablenotemark{b} & Single core ($60\text{--}200\,\mathrm{mas}$ shift) & $16.0\text{--}19.8$ & 12 & $0.74\,\mathrm{mas}$ med & $1/12$ null FPR ($0/12$) & $+0.0$ ($0/144$ sectors) \\
5-star stress\tablenotemark{b} & Host ($135\,\mathrm{mas}$) or $85\,\mathrm{mas}$ pair & $16.5\text{--}19.8$ & 12 & $144/144$ $3\sigma$ cov. & $12/12$ \texttt{Resolved} & $+165.9$ to $+16{,}900.0$ \\
\hline
\multicolumn{7}{c}{\textit{Panel C: 5-Fold Stratified Cross-Validation of Non-Parametric \GaiaTube{} vs.\ 4-Parameter Exponential Disk}} \\
Unresolved core & 3C 287 ($f_{\mathrm{extra,tr}} = 1.0\%$) & 17.99 & 5 splits & Unscaled $-1.4$ & Parity ($2/5$ $>0$) & $-1.4$ ($[-33.0,\,+25.3]$) \\
Smooth host & 1744+260 ($f_{\mathrm{extra,tr}} = 15.2\%$) & 18.78 & 5 splits & Unscaled $-28.0$ & Smooth disk suffices & $-15.2$ ($[-73.0,\,-2.2]$) \\
Asymmetric host & 0003+380 ($f_{\mathrm{extra,tr}} = 6.9\%$) & 18.45 & 5 splits & Unscaled $+534.1$ & Non-param.\ $5/5$ & $+306.0$ ($[+249.4,\,+323.2]$) \\
\textit{HST}-blank host & NGC 76 ($f_{\mathrm{extra,tr}} = 54.9\%$) & 18.39 & 5 splits & Unscaled $+419.0$ & Non-param.\ $5/5$ & $+17.3$ ($[+14.3,\,+23.9]$) \\
Dusty cone host & NGC 1052 ($f_{\mathrm{extra,tr}} = 39.2\%$) & 17.30 & 5 splits & Unscaled $+1{,}022.0$ & Non-param.\ $5/5$ & $+31.2$ ($[+27.5,\,+37.4]$) \\
$<4.5\,\mathrm{pc}$ cusp & M81* ($f_{\mathrm{extra,tr}} = 31.8\%$) & 15.19 & 5 splits & Unscaled $+2{,}051.7$ & Non-param.\ $5/5$ & $+42.2$ ($[+39.6,\,+48.1]$) \\
\enddata
\tablenotetext{a}{Sixteen-trial bright-limit ($G=15.5$) calibrator ablation splitting five field stars into two ``truth'' stars versus only three disjoint inversion calibrators without the $15\%$ flat-field floor, demonstrating why the survey pipeline requires five matched calibrators plus Equation~(\ref{eq:variance}).}
\tablenotetext{b}{Injections include $50\%$ per-transit nuclear flares, $1.8\,\mathrm{mas}$ attitude jitter, cross-star LSF mismatch, and $27.\!\!^\circ8$ or $91.\!\!^\circ3$ azimuthal missing wedges.}
\end{deluxetable*}

Table~\ref{tab:benchmarks} (Panel B) and Figure~\ref{fig:benchmarks}(d) summarize 72 synthetic 1D injection--recovery trials on $96 \times 96$ grids spanning both baseline resolution sweeps and adversarial stress tests. Across the 32 Window Class 2 five-star baseline trials ($G = 17.5$ and $G = 18.8$), single displaced point cores shifted by $15\text{--}70\,\mathrm{mas}$ yield a $0.0\%$ ($0/12$) null-trial false-positive rate (null FPR) with $0.86\,\mathrm{mas}$ median nuclear localization error ($1.03\,\mathrm{mas}$ at $G = 17.5$; $0.69\,\mathrm{mas}$ at $G = 18.8$). Injecting secondary point components alongside a variable core establishes the empirical 1D resolution boundary: pairs separated by $20\,\mathrm{mas}$ ($0.34$ AL pix, inside the central coronagraphic trough of $S(\bm{\xi})$) remain indistinguishable from a shifted single core ($0/4$), whereas $40\,\mathrm{mas}$ ($0.68$ AL pix) pairs are super-resolved at $G = 17.5$ ($2/2$ \texttt{Resolved}, median scaled gain $+34.6$), and all pairs at $65\text{--}140\,\mathrm{mas}$ ($1.10\text{--}2.38$ AL pix) are cleanly resolved down to $G = 18.8$ ($12/12$ \texttt{Resolved}, median gains $+188.4$ to $+5{,}002.7$).

An explicit 16-trial bright-limit ($G = 15.5$) ablation in Table~\ref{tab:benchmarks} demonstrates why five calibrator stars and our flat-field floor are essential: splitting five field stars around \object[PKS 0208-512]{0208$-$512} into two ``truth'' stars versus only three disjoint inversion calibrators without the $15\%$ flat-field floor preserves sub-milliarcsecond core astrometry ($0.34\,\mathrm{mas}$ median error) and zero false $3\sigma$ sectors ($0/6$), but allows sub-percent LSF wing differences at high photon count to trigger $3/6$ global-branch false positives. Restoring the full five-star calibrator protocol in our 24-trial adversarial stress suite ($16.0 \le G \le 19.8$) combines $50\%$ nuclear flares, $1.8\,\mathrm{mas}$ attitude jitter, cross-star LSF mismatch, and $27.\!\!^\circ8$ or $91.\!\!^\circ3$ missing wedges. Under these combined perturbations, false $3\sigma$ sectors stay at $0/144$ ($0/12$ per-target $3\sigma$-sector null FPR) and $11/12$ single-core trials remain unresolved ($0.74\,\mathrm{mas}$ median core error, crossed only when $G = 16.0$ cross-star LSF mismatch, a $200\,\mathrm{mas}$ shift, and a $91.\!\!^\circ3$ gap coincide). Conversely, all $12/12$ extended stress injections---elliptical exponential hosts ($135\,\mathrm{mas}$ scale radius, axis ratio $0.55$, $35\%$ host-to-core flux) and $85\,\mathrm{mas}$ pairs---are recovered down to $G = 19.8$, with true sector flux enclosed inside $144/144$ ($100\%$) directional $3\sigma$ intervals.

\subsection{Pure-Optical Classification, Null-Trial False-Positive Rate, and Threshold Sensitivity}
\label{subsec:classification}

\begin{figure*}[t!]
\centering
\includegraphics[width=\textwidth]{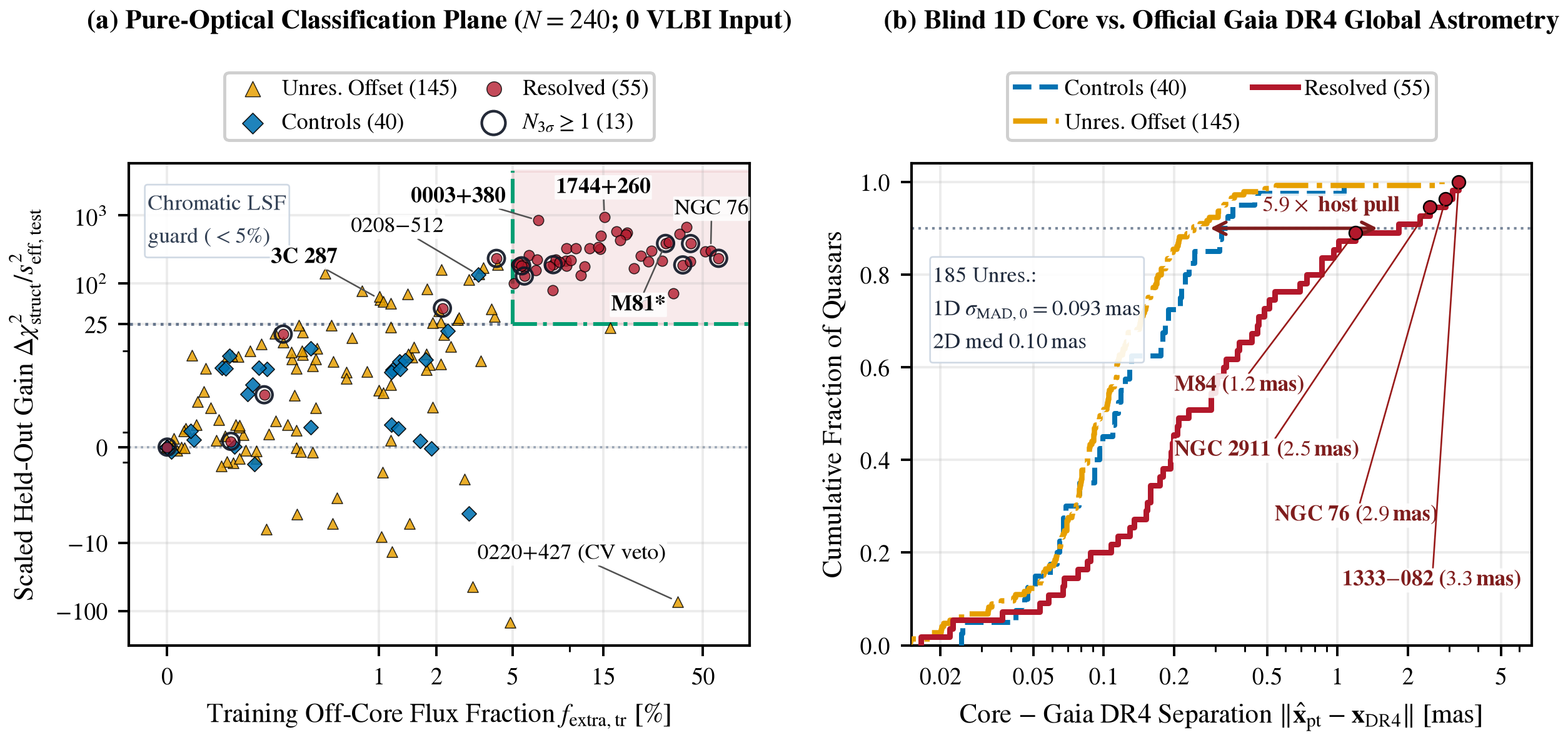}
\caption{Pure-optical morphological classification and internal \textit{Gaia} DR4 astrometric consistency across all 240 ICRF3 quasars. (a) Classification plane pairing training off-core flux fraction $f_{\mathrm{extra,tr}}$ with noise-scaled 80/20 held-out gain $\Delta\chi^2_{\mathrm{struct}}/s_{\mathrm{eff,test}}^2$ across 40 controls (blue diamonds; $0/40$ null FPR), 145 unresolved offset quasars (amber triangles), and 55 resolved systems (crimson circles; dark outer rings denote $N_{3\sigma} \ge 1$). Shading marks the global \texttt{Resolved} quadrant ($f_{\mathrm{extra,tr}} \ge 5\%$ and gain $\ge 25$); out-of-sample cross-validation vetoes noisy training overfit on faint blazar 0220+427 (3C 66A, gain $-72.7$), while full-data localized $3\sigma$ bounds catch single-sector companion candidate 0403$-$179 ($N_{3\sigma}=1$). (b) Cumulative 2D separation $\|\hat{\bm{x}}_{\mathrm{pt}} - \bm{x}_{\mathrm{DR4}}\|$ from official \textit{Gaia} DR4 coordinates: 185 unresolved nuclei match DR4 to $\sigma_{\mathrm{MAD},0} = 0.093\,\mathrm{mas}$, whereas sub-arcsecond host light pulls DR4 centroids by $5.9\times$ at the 90th percentile ($1.58\,\mathrm{mas}$).}
\label{fig:classification}
\end{figure*}

Real broad-line quasar spectra differ slightly in spectral slope and emission-line equivalent width from broadband-matched field stars. Our 40 ICRF3 Defining controls empirically bound this chromatic LSF mismatch across $13.67 \le G \le 19.65$ (Figure~\ref{fig:classification}(a); Table~\ref{tab:catalog}). No control triggers a $3\sigma$ sector ($0/40$), and 39 of 40 ($97.5\%$, $95\%$ Clopper--Pearson interval $[86.8\%, 99.9\%]$) exhibit scaled held-out gains below $20$. On the single bright control exceeding a gain of $25$---0208$-$512 ($G = 16.60$, gain $+132.6$)---as well as 20 high-photon $N_{3\sigma} = 0$ offset quasars, $1\%\text{--}3\%$ chromatic LSF wing residuals produce positive held-out gains while the paired training off-core flux fraction $f_{\mathrm{extra,tr}}$ stays strictly below $5\%$ (median $2.1\%$).

In $2.\!\!''12$-wide 1D strip tomography, two complementary morphological regimes arise. Diffuse circumnuclear hosts broaden many scan orientations simultaneously---generating large global held-out gains even when individual $30^\circ$ outer wedges trade flux across missing-wedge modes ($N_{3\sigma} = 0$)---whereas faint, localized off-core knots or companions ($<5\%$ of total flux) lock tightly onto a single azimuthal wedge ($N_{3\sigma} \ge 1$). From \textit{Gaia} data alone, we therefore classify a quasar as \texttt{Resolved} when it satisfies either the global cross-validated branch ($f_{\mathrm{extra,tr}} \ge 5\%$ and $\Delta\chi^2_{\mathrm{struct}}/s_{\mathrm{eff,test}}^2 \ge 25$) or the localized directional branch ($N_{3\sigma} \ge 1$); all remaining sources are classified as \texttt{Unresolved}. Across our 240 quasars, 49 satisfy the global branch and 13 satisfy the directional branch (7 satisfying both and 6 sector-only, including \object[ICRF J040612.2-174957]{0403$-$179}, where the $80\%$ training split sets $f_{\mathrm{extra,tr}} = 0.0\%$ while $100\%$ of transits yield $N_{3\sigma} = 1$).

Under this frozen rule, $0$ of $40$ Defining controls are classified as \texttt{Resolved}, yielding an empirical control null-trial false-positive rate (null FPR) of $0.0\%$ (one-sided $95\%$ Clopper--Pearson upper bound $< 7.2\%$; two-sided $95\%$ interval $[0.0\%, 8.8\%]$). Simultaneously, held-out cross-validation vetoes noise overfitting on faint sources such as blazar \object[3C 66A]{0220+427} ($G = 19.38$, $f_{\mathrm{extra,tr}} = 36.9\%$, held-out gain $-72.7$; Figure~\ref{fig:classification}(a)). Across the 200 radio-offset quasars, \GaiaTube{} classifies $145/200$ ($72.5\%$; $95\%$ Clopper--Pearson interval $[65.8\%, 78.6\%]$, unweighted bootstrap $95\%$ interval $[66.0\%, 78.5\%]$) as optically \texttt{Unresolved} nuclei and $55/200$ ($27.5\%$; $95\%$ interval $[21.4\%, 34.2\%]$) as \texttt{Resolved} sub-arcsecond systems.

\begin{deluxetable*}{lcccccc}
\tabletypesize{\scriptsize}
\setlength{\tabcolsep}{3.5pt}
\tablecaption{Pure-Optical Classification Threshold-Perturbation Sensitivity and Official \textit{Gaia} DR4 \texttt{RUWE} Concordance\label{tab:perturbation}}
\tablehead{
\colhead{Perturbed Cut or} & \colhead{Gain $\ge 15$} & \colhead{Gain $\ge 20$} & \colhead{Gain $\ge 25$ (Default)} & \colhead{Gain $\ge 30$} & \colhead{Gain $\ge 40$} & \colhead{Control Null FPR} \\
\colhead{\texttt{RUWE} Stratum} & \colhead{\texttt{Unres.} ($N/200$)} & \colhead{\texttt{Unres.} ($N/200$)} & \colhead{\texttt{Unres.} ($N/200$)} & \colhead{\texttt{Unres.} ($N/200$)} & \colhead{\texttt{Unres.} ($N/200$)} & \colhead{($N_{\mathrm{FP}}/40$, Gain $\ge 25$)}
}
\startdata
\multicolumn{7}{c}{\textit{Panel A: 2D Perturbation of Global Classification Thresholds $(f_{\mathrm{cut}}, \mathrm{Gain}_{\mathrm{cut}})$ Around Frozen $(5\%, 25)$}} \\
$f_{\mathrm{extra,tr}} \ge 3\%$ & $139$ ($69.5\%$) & $139$ ($69.5\%$) & $140$ ($70.0\%$) & $140$ ($70.0\%$) & $141$ ($70.5\%$) & $1/40$ ($2.5\%$; 0208$-$512) \\
$f_{\mathrm{extra,tr}} \ge 4\%$ & $142$ ($71.0\%$) & $142$ ($71.0\%$) & $143$ ($71.5\%$) & $143$ ($71.5\%$) & $144$ ($72.0\%$) & $0/40$ ($0.0\%$) \\
$f_{\mathrm{extra,tr}} \ge 5\%$ (Default) & $144$ ($72.0\%$) & $144$ ($72.0\%$) & $145$ ($72.5\%$) & $145$ ($72.5\%$) & $145$ ($72.5\%$) & $0/40$ ($0.0\%$) \\
$f_{\mathrm{extra,tr}} \ge 6\%$ & $149$ ($74.5\%$) & $149$ ($74.5\%$) & $150$ ($75.0\%$) & $150$ ($75.0\%$) & $150$ ($75.0\%$) & $0/40$ ($0.0\%$) \\
$f_{\mathrm{extra,tr}} \ge 7\%$ & $153$ ($76.5\%$) & $153$ ($76.5\%$) & $154$ ($77.0\%$) & $154$ ($77.0\%$) & $154$ ($77.0\%$) & $0/40$ ($0.0\%$) \\
\hline
\multicolumn{7}{c}{\textit{Panel B: Concordance Between Pure-Optical \GaiaTube{} Class and Scalar \textit{Gaia} DR4 \texttt{RUWE} ($200$ Offset Quasars + $40$ Controls)}} \\
\texttt{RUWE} $< 1.05$ & \multicolumn{2}{c}{Controls: $38/38$ \texttt{Unres.} ($100.0\%$)} & \multicolumn{2}{c}{Offset \texttt{Unres.}: $111/113$ ($98.2\%$)} & \multicolumn{2}{c}{Offset \texttt{Res.}: $2/113$ ($1.8\%$)} \\
$1.05 \le \texttt{RUWE} < 1.15$ & \multicolumn{2}{c}{Controls: $2/2$ \texttt{Unres.} ($100.0\%$)} & \multicolumn{2}{c}{Offset \texttt{Unres.}: $27/39$ ($69.2\%$)} & \multicolumn{2}{c}{Offset \texttt{Res.}: $12/39$ ($30.8\%$)} \\
$1.15 \le \texttt{RUWE} < 1.30$ & \multicolumn{2}{c}{Controls: $0$ targets} & \multicolumn{2}{c}{Offset \texttt{Unres.}: $5/20$ ($25.0\%$)} & \multicolumn{2}{c}{Offset \texttt{Res.}: $15/20$ ($75.0\%$)} \\
\texttt{RUWE} $\ge 1.30$ & \multicolumn{2}{c}{Controls: $0$ targets} & \multicolumn{2}{c}{Offset \texttt{Unres.}: $2/28$ ($7.1\%$)} & \multicolumn{2}{c}{Offset \texttt{Res.}: $26/28$ ($92.9\%$)} \\
\enddata
\tablecomments{At fixed $f_{\mathrm{extra,tr}} \ge 5\%$, varying the gain threshold across $[15, 40]$ flips only one faint quasar (\object[ICRF J192043.0-383106]{1917$-$386}, $G=19.67$, $K=32$, $f_{\mathrm{extra,tr}}=16.3\%$, gain $+22.2$). A scalar \texttt{RUWE} $< 1.15$ point-source cut misses $14/55$ ($25.5\%$) of \texttt{Resolved} systems.}
\end{deluxetable*}

Three sensitivity checks confirm that this $\sim 72\%$ unresolved majority is neither a selection-ranking artifact nor sensitive to boundary placement (Table~\ref{tab:perturbation}). First, reweighting the 200 offset quasars by inverse optical-photon selection priority ($10^{0.22(G - 18.5)}$ clipped to $[0.25, 4.0]$, scaling inversely with Poisson-plus-readout photon signal-to-noise; Kish effective sample size $N_{\mathrm{eff}} = 172.5$) yields a $71.0\%$ weighted \texttt{Unresolved} fraction ($95\%$ unequal-weight bootstrap interval $[64.1\%, 77.7\%]$). Equal-count $G$-magnitude quartiles ($N = 50$ each across $15.19\text{--}17.90$, $17.92\text{--}18.64$, $18.64\text{--}19.20$, and $19.21\text{--}19.80$) likewise remain flat at $76.0\%$, $78.0\%$, $68.0\%$, and $68.0\%$ \texttt{Unresolved}. Second, varying classification thresholds across the entire 25-cell grid $f_{\mathrm{cut}} \in [3\%, 7\%] \times \mathrm{Gain}_{\mathrm{cut}} \in [15, 40]$ keeps the \texttt{Unresolved} fraction within $69.5\%\text{--}77.0\%$ ($71.0\%\text{--}77.0\%$ across the zero-control-null-FPR domain $f_{\mathrm{cut}} \in [4\%, 7\%]$); at $f_{\mathrm{cut}} = 5\%$, sweeping the gain cut across $[15, 40]$ changes at most $1/200$ quasars. Third, comparing against scalar DR4 \texttt{RUWE} (Table~\ref{tab:perturbation}, Panel B) shows strong concordance at the extremes ($98.2\%$ \texttt{Unresolved} at $\mathrm{RUWE} < 1.05$; $92.9\%$ \texttt{Resolved} at $\mathrm{RUWE} \ge 1.30$) while revealing that a conventional $\mathrm{RUWE} < 1.15$ point-source cut misses $14$ of $55$ ($25.5\%$) \texttt{Resolved} sub-arcsecond systems.

\subsection{Parametric Cross-Validation and Internal \textit{Gaia} DR4 Astrometric Consistency}
\label{subsec:exp_and_dr4}

To test whether non-parametric 2D tomography improves upon smooth parametric host modeling \citep[e.g.,][]{Ducourant2026}, we fit a four-parameter elliptical exponential disk (flux, scale radius, axis ratio, and position angle centered at $\hat{\bm{x}}_{\mathrm{pt,tr}}$) across five stratified 80/20 splits on six representative targets (Figure~\ref{fig:benchmarks}(d); Table~\ref{tab:benchmarks}, Panel C). Both methods assign $\le 1\%$ off-core flux to unresolved 3C 287 (median scaled gain difference $-1.4$) and achieve comparable held-out fits on smooth circumnuclear host 1744+260 (unscaled median $+1{,}729.9$ versus $+1{,}781.5$; scaled difference $-15.2$). On all four asymmetric, dusty, or cuspy resolved hosts---0003+380, \object{NGC 76}, NGC 1052, and \object[M81]{M81*}---however, non-parametric \GaiaTube{} outperforms the best-fit exponential disk on $5/5$ splits per target by unscaled medians of $+419.0$ to $+2{,}051.7$ (scaled gains $+17.3$ to $+306.0$).

Official \textit{Gaia} DR4 global catalog coordinates $\bm{x}_{\mathrm{DR4}}$ provide an independent internal astrometric check on our pure-optical split (Figure~\ref{fig:classification}(b)). Throughout this paper, we denote zero-centered coordinate scaled MAD by $\sigma_{\mathrm{MAD},0} \equiv 1.4826\,\mathrm{med}|\Delta x|$ to distinguish astrometric dispersion from median-centered fractional flux variability $V_{\mathrm{MAD}}$. Across all 185 \texttt{Unresolved} quasars, our blind 1D nuclear positions match $\bm{x}_{\mathrm{DR4}}$ to a pooled-coordinate $\sigma_{\mathrm{MAD},0} = 0.093\,\mathrm{mas}$ ($\Delta\alpha^*$: $0.101\,\mathrm{mas}$, $\Delta\delta$: $0.084\,\mathrm{mas}$; median 2D separation $0.103\,\mathrm{mas}$, 90th percentile $0.268\,\mathrm{mas}$). Across the 55 \texttt{Resolved} systems, asymmetric sub-arcsecond emission pulls single-source DR4 catalog centroids away from the point nucleus, elevating $\sigma_{\mathrm{MAD},0}$ by $2.4\times$ to $0.222\,\mathrm{mas}$ and expanding the 90th-percentile 2D separation by $5.9\times$ to $1.575\,\mathrm{mas}$ (reaching $1.2\text{--}3.3\,\mathrm{mas}$ in \object{M84}, \object{NGC 2911}, NGC 76, and \object[ICRF J133608.2-082951]{1333$-$082}).

\section{External Multi-Facility Optical Imaging and Time-Domain Validation}
\label{sec:validation}

We next test our blind nuclear positions, 2D surface-brightness maps, and host-deblended light curves against external optical imaging and monitoring. To prevent any circular astrometric coupling, archival \textit{HST} and SDSS frames are tied exclusively to epoch-propagated \textit{Gaia} field stars ($>5''$ from the quasar, with the quasar itself withheld from the world-coordinate solution).

\subsection{Unsaturated Star-Tied Archival \textit{HST} Astrometry and PSF-Subtracted Morphology}
\label{subsec:hst}

Querying the Mikulski Archive for Space Telescopes (MAST) across all 240 quasars reveals that 192 targets ($80.0\%$) lack archival \textit{HST} observations. Among the 48 targets with archival files, excluding pre-refurbishment or uncalibrated Level-2 exposures (11), near-infrared-only NICMOS/WFC3-IR frames (4), narrow-field frames containing fewer than five unsaturated \textit{Gaia} stars at $\mathrm{RUWE} < 1.18$ (12), and saturated quasar cores (9 targets at $16.4 \le G \le 17.8$ exhibiting zero-weight core flags or inner $65\,\mathrm{mas}$ mean-to-peak ratios $\ge 0.80$) yields 12 unsaturated, star-tied Level-3 optical benchmarks ($17.56 \le G \le 19.67$, tied to $N_\star = 6\text{--}82$ field \textit{Gaia} stars; Table~\ref{tab:hst}). Six of these 12 benchmarks originate from homogeneous \textit{HST} ACS/WFC F606W snapshot program GO-16761 (PI: E.~T.\ Meyer).

\begin{deluxetable*}{llccccccccc}
\tabletypesize{\scriptsize}
\setlength{\tabcolsep}{2.2pt}
\tablecaption{Unsaturated Field-Star-Tied Archival \textit{HST} Optical Astrometry and PSF-Subtracted Morphology Benchmarks ($N = 12$)\label{tab:hst}}
\tablehead{
\colhead{ICRF3 Name} & \colhead{Alias} & \colhead{$G$} & \colhead{\textit{HST} Camera} & \colhead{Epoch} & \colhead{$N_\star$ / Tie} & \colhead{$\hat{\bm{x}}_{\mathrm{pt}} - \bm{x}_{\mathrm{ICRF3}}$} & \colhead{$\bm{x}_{\mathrm{HST}} - \bm{x}_{\mathrm{ICRF3}}$} & \colhead{$\Delta_{\mathrm{2D}}$} & \colhead{$f_{\mathrm{extra}}$ (\%)} & \colhead{\GaiaTube{}} \\
\colhead{} & \colhead{} & \colhead{(mag)} & \colhead{/ Filter} & \colhead{(yr)} & \colhead{($\mathrm{mas}$)} & \colhead{($\mathrm{mas}$)} & \colhead{($\mathrm{mas}$)} & \colhead{($\mathrm{mas}$)} & \colhead{GT / \textit{HST}} & \colhead{Class}
}
\startdata
J082324.7+222303 & 0820+225 & 17.56 & ACS/WFC F606W & 2021.89 & $14$ ($1.5,1.2$) & $(-1.9,-4.9)$ & $(+1.9,-9.7)$ & $6.2$ & $0.0$ / $12.2$ & Unresolved \\
J054236.1+495107 & 3C 147 & 17.72 & WFPC2/PC F555W & 1999.26 & $13$ ($3.4,5.5$) & $(+1.1,+1.3)$ & $(-1.9,-26.3)$ & $27.7$ & $0.8$ / $12.0$ & Unresolved \\
J235553.5+154126 & 2353+154 & 17.89 & ACS/WFC F606W & 2021.88 & $6$ ($1.6,2.7$) & $(-6.2,-24.3)$ & $(-6.2,-23.3)$ & $1.0$ & $0.6$ / $4.7$ & Unresolved \\
J133037.6+250910 & 3C 287 & 17.99 & WFC3/UVIS F606W & 2013.36 & $7$ ($1.3,0.6$) & $(+7.3,+39.8)$ & $(+7.1,+38.8)$ & $1.1$ & $1.0$ / $14.2$ & Unresolved \\
J080757.5+043234 & 0805+046 & 18.19 & ACS/WFC F606W & 2021.89 & $33$ ($2.4,1.2$) & $(-4.2,+3.6)$ & $(-3.0,+8.2)$ & $4.8$ & $0.8$ / $4.9$ & Unresolved \\
J202006.5+294214 & 2018+295 & 19.31 & WFPC2/PC F555W & 1999.05 & $75$ ($1.8,2.1$) & $(+0.9,+35.0)$ & $(+3.7,+37.7)$ & $4.0$ & $0.0$ / $1.8$ & Unresolved \\
J043236.5+413828 & 0429+415 & 19.67 & WFC3/UVIS F606W & 2021.04 & $48$ ($0.9,0.9$) & $(+30.3,+25.1)$ & $(+29.7,+21.6)$ & $3.6$ & $0.0$ / $7.4$ & Unresolved \\
\hline
J000557.1+382015 & 0003+380 & 18.45 & ACS/WFC F606W & 2021.87 & $20$ ($2.9,2.1$) & $(+5.3,-4.6)$ & $(+2.5,-15.6)$ & $11.3$ & $6.9$ / $36.2$ & Resolved \\
J174648.2+260320 & 1744+260 & 18.78 & ACS/WFC F606W & 2021.87 & $42$ ($2.4,3.2$) & $(+3.7,-2.7)$ & $(+13.6,-14.5)$ & $15.4$ & $15.2$ / $41.6$ & Resolved \\
J140729.7$-$270104 & 1404$-$267 & 18.81 & WFC3/UVIS F814W & 2011.09 & $20$ ($1.0,1.4$) & $(+4.2,+0.2)$ & $(+3.2,+7.0)$ & $6.9$ & $12.7$ / $82.3$ & Resolved \\
J122503.7+125313 & M84 & 18.97 & ACS/WFC F475W & 2003.06 & $8$ ($1.2,2.3$) & $(-2.9,-7.8)$ & $(+1.4,+6.0)$ & $14.5$ & $42.7$ / $34.9$ & Resolved \\
J050356.7+340328 & 0500+339 & 19.57 & ACS/WFC F606W & 2021.86 & $82$ ($1.3,3.0$) & $(+12.7,+14.0)$ & $(+15.2,-1.3)$ & $15.5$ & $9.6$ / $42.6$ & Resolved \\
\enddata
\tablecomments{All \textit{HST} frames are tied exclusively to $N_\star$ unsaturated \textit{Gaia} DR4 stars $>5''$ from the quasar (parentheses give $(\sigma_{\alpha^*,\mathrm{tie}}, \sigma_{\delta,\mathrm{tie}})$). Here $\Delta_{\mathrm{2D}} \equiv \|\bm{x}_{\mathrm{HST}} - \hat{\bm{x}}_{\mathrm{pt}}\|_2$, and $f_{\mathrm{extra}}$ (GT / \textit{HST}) lists paired training-split $f_{\mathrm{extra,tr}}$ alongside ePSF-subtracted \textit{HST} annular off-core flux $f_{\mathrm{extra,HST}}$ across $0.\!\!''085 < r \le 0.\!\!''60$.}
\end{deluxetable*}

\begin{figure*}[t!]
\centering
\includegraphics[width=0.83\textwidth]{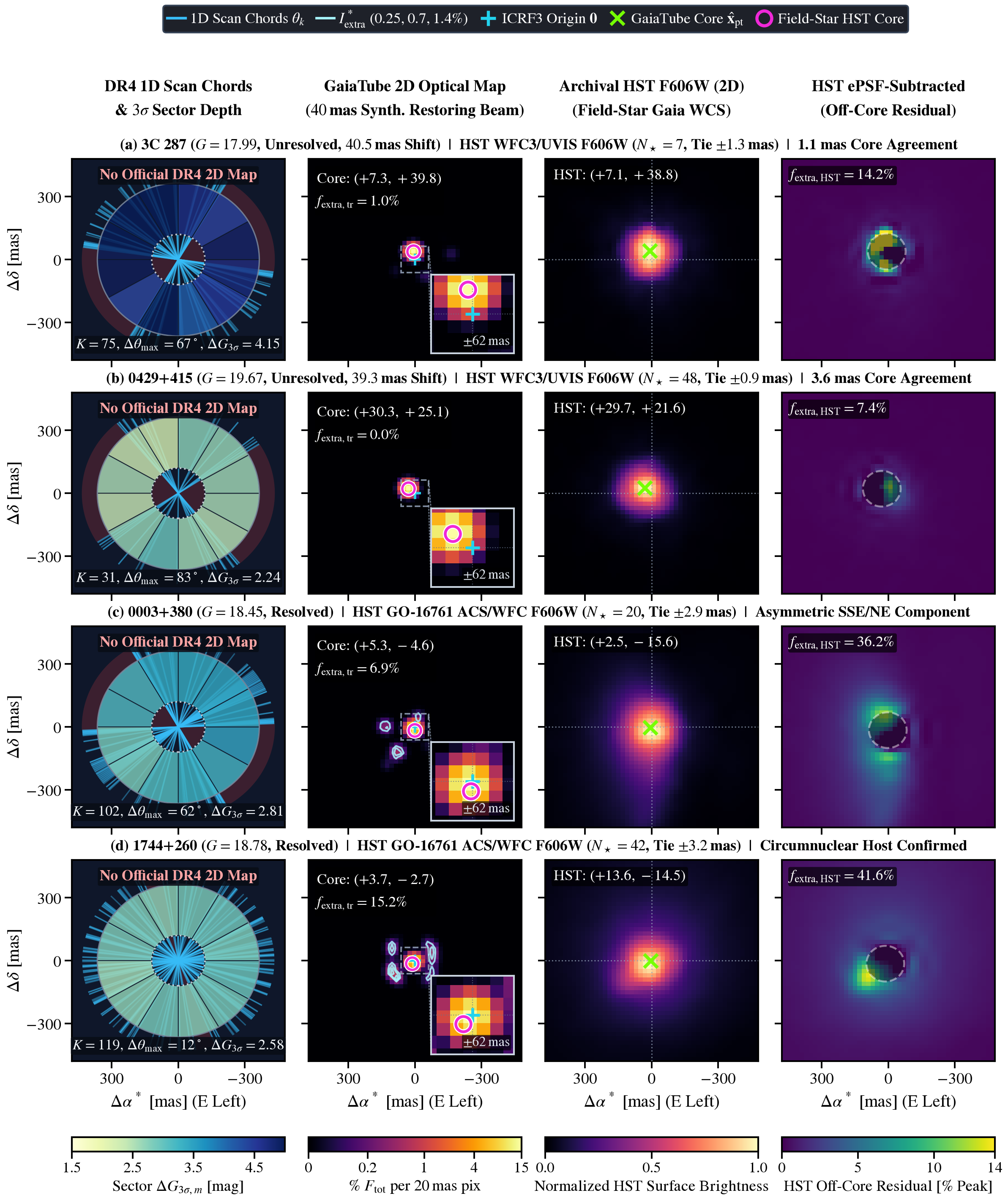}
\caption{Side-by-side comparison of pure-optical \GaiaTube{} 1D reconstructions against unsaturated, star-tied archival \textit{HST} F606W imaging for four quasars lacking official DR4 2D maps (North up, East left, referenced post-fit to ICRF3 $\bm{0}$). Columns show: (1) 1D scan chords $\theta_k$ (red sectors flag maximum missing wedge $\Delta\theta_{\max}$) and $0.\!\!''12\text{--}0.\!\!''56$ directional $3\sigma$ contrast annulus $\Delta G_{3\sigma,m}$; (2) \GaiaTube{} 2D display maps rendered with a $40\,\mathrm{mas}$-FWHM synthesized restoring beam (Eq.~\ref{eq:disp}; cyan $I_{\mathrm{extra}}^*$ contours at $0.25\%$, $0.7\%$, $1.4\%$ of $F_{\mathrm{tot}}$ per $20\,\mathrm{mas}$ pixel, depressed inside $r \lesssim 76\,\mathrm{mas}$ by Schur core projection) and $\pm 62\,\mathrm{mas}$ zoom insets comparing ICRF3 $\bm{0}$ (cyan plus) and \textit{HST} core (magenta circle); (3) star-tied 2D \textit{HST} frames overlaid with \GaiaTube{} core $\hat{\bm{x}}_{\mathrm{pt}}$ (green cross) and ICRF3 $\bm{0}$ dotted crosshairs; and (4) ePSF-subtracted \textit{HST} off-core residuals outside $r = 0.\!\!''085$ (dashed circle) for unresolved (a) 3C 287 and (b) 0429+415, and resolved (c) 0003+380 and (d) 1744+260.}
\label{fig:hst_montage}
\end{figure*}

\begin{figure*}[t!]
\centering
\includegraphics[width=\textwidth]{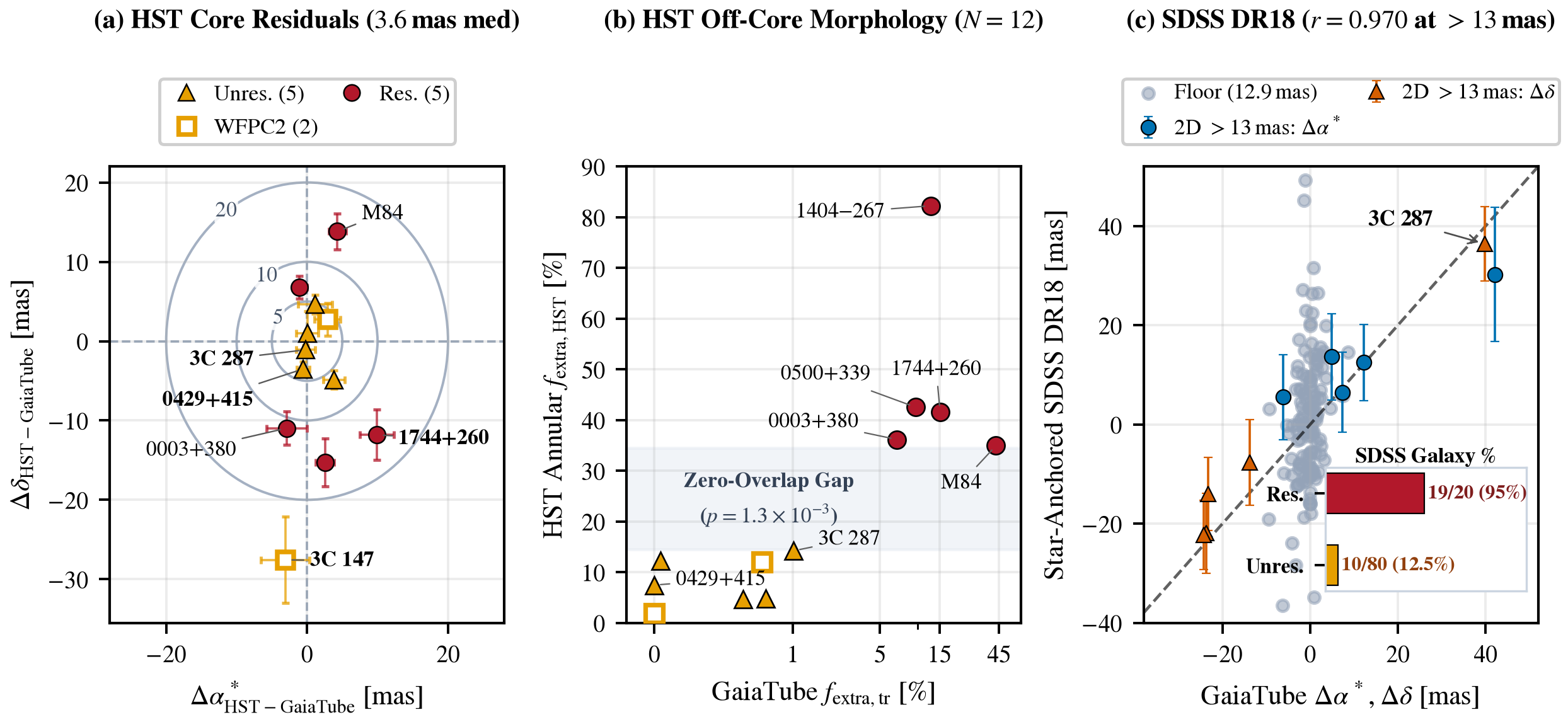}
\caption{External space- and ground-based astrometric and morphological validation. (a) Star-tied \textit{HST} minus \GaiaTube{} 2D core residuals across all 12 unsaturated optical benchmarks (Table~\ref{tab:hst}; $3.6\,\mathrm{mas}$ median across five modern-camera unresolved cores; rings mark $5$, $10$, and $20\,\mathrm{mas}$). (b) Zero-overlap separation in \textit{HST} ePSF-subtracted annular off-core flux fraction $f_{\mathrm{extra,HST}}$ ($0.\!\!''085 < r \le 0.\!\!''60$) between seven \texttt{Unresolved} and five \texttt{Resolved} quasars ($p = 1.3 \times 10^{-3}$). (c) Decade-baseline star-anchored SDSS DR18 ($1999\text{--}2009$) versus \GaiaTube{} core offsets across all 70 point-like unresolved quasars ($12.9\,\mathrm{mas}$ SDSS single-epoch floor; $r = 0.970$ across the five $>13\,\mathrm{mas}$ displaced cores), with inset showing SDSS galaxy classification rates across $N = 100$ imaged targets.}
\label{fig:external}
\end{figure*}

Across the five \texttt{Unresolved} quasars observed with modern \textit{HST} detectors (ACS/WFC or WFC3/UVIS), 2D separations between star-tied \textit{HST} peaks and our blind \textit{Gaia} 1D nuclei span $1.0\text{--}6.2\,\mathrm{mas}$ with a median of $3.6\,\mathrm{mas}$ (Figures~\ref{fig:hst_montage} and \ref{fig:external}(a); Table~\ref{tab:hst}). Including two 1999 WFPC2/PC exposures---$4.0\,\mathrm{mas}$ on \object[ICRF J202006.5+294214]{2018+295} at $G = 19.31$ and $27.7\,\mathrm{mas}$ on distortion-limited \object{3C 147}---yields a $4.0\,\mathrm{mas}$ median across all seven unresolved benchmarks (all observed in F555W or F606W close to the \textit{Gaia} $G$ pivot wavelength). Across the five \texttt{Resolved} hosts, 2D separations widen to $6.9\text{--}15.5\,\mathrm{mas}$ (median $14.5\,\mathrm{mas}$) as asymmetric circumnuclear dust and stellar cusps pull both single-epoch 2D \textit{HST} peaks and Stage-2 1D nuclear centroids; across all 12 benchmarks (24 $\Delta\alpha^*, \Delta\delta$ components), VLBI-referenced \GaiaTube{} and \textit{HST} core offsets correlate at $r = 0.858$ ($p = 8.4 \times 10^{-8}$). Agreement reaches $1.0\,\mathrm{mas}$ on \object[ICRF J235553.5+154126]{2353+154}, $3.6\,\mathrm{mas}$ near our faint limit ($G = 19.67$) on 0429+415 ($\pm 0.9\,\mathrm{mas}$ tie; Figure~\ref{fig:hst_montage}(b)), and $1.1\,\mathrm{mas}$ on compact steep-spectrum quasar 3C 287 \citep{Fanti1990}, placing its optical accretion disk at $(+7.3, +39.8)\,\mathrm{mas}$ from ICRF3 versus $(+7.1, +38.8)\,\mathrm{mas}$ in WFC3/UVIS F606W (Figure~\ref{fig:hst_montage}(a)). This blind optical localization independently confirms multi-frequency VLBI evidence that ICRF3 locked onto a bright southwest radio-jet hotspot while the true AGN nucleus lies $\sim 40\,\mathrm{mas}$ north-northeast \citep{Titov2022,Frey2025,Popkov2025}.

Empirical 2D PSF subtraction on the 12 \textit{HST} frames independently confirms our morphological classification with zero overlap in annular ($0.\!\!''085 < r \le 0.\!\!''60$) off-core flux fraction $f_{\mathrm{extra,HST}}$ (one-sided Mann--Whitney $p = 1.3 \times 10^{-3}$; Figure~\ref{fig:external}(b), Table~\ref{tab:hst}). All seven \texttt{Unresolved} targets sit at $f_{\mathrm{extra,HST}} = 1.8\%\text{--}14.2\%$ (median $7.4\%$, set by \textit{HST} breathing and ePSF wing residuals), whereas all five \texttt{Resolved} targets span $34.9\%\text{--}82.3\%$ (median $41.6\%$, from M84 to \object[PKS 1404-267]{1404$-$267}, plus $70.1\%$ in an unsaturated narrow-field WFC3/UVIS F547M frame of M81* containing fewer than five stars). Within homogeneous ACS/WFC F606W program GO-16761, every unsaturated \texttt{Unresolved} quasar is cleanly point-like (including \object[ICRF J082324.7+222303]{0820+225}, 2353+154, and \object[ICRF J080757.5+043234]{0805+046}), while every \texttt{Resolved} quasar exhibits extended optical structure matching \GaiaTube{}'s 2D maps---recovering both the asymmetric south-southeast and northeast components of 0003+380 ($F_{\mathrm{opp}}/F_{\mathrm{main}} = 0.07$) and the smooth host of 1744+260 (Figures~\ref{fig:hst_montage}(c,d), plus \object[ICRF J050356.7+340328]{0500+339}). Because Schur projection absorbs centrally concentrated host emission within $r \lesssim 76\,\mathrm{mas}$ into the nuclear pedestal, $f_{\mathrm{extra,tr}}$ provides a conservative lower bound relative to annular $f_{\mathrm{extra,HST}}$ on smooth hosts while preserving their zero-overlap class separation.

\subsection{Decade-Baseline Star-Anchored SDSS DR18 Astrometry and Galaxy Classification}
\label{subsec:sdss}

Archival SDSS DR18 imaging \citep{Almeida2023_sdss18} extends external validation to 100 sample quasars observed $10\text{--}18\,\mathrm{yr}$ prior to \textit{Gaia} DR4 ($1999\text{--}2009$; Figure~\ref{fig:external}(c)). Morphologically, the SDSS photometric pipeline classifies $19$ of $20$ \texttt{Resolved} targets ($95.0\%$) as extended galaxies (\texttt{type} $= 3$) compared with only $10$ of $80$ \texttt{Unresolved} targets ($12.5\%$; one-sided Fisher exact $p = 2.7 \times 10^{-12}$). Astrometrically, re-anchoring each SDSS $r$-band frame to $27\text{--}145$ isolated \textit{Gaia} stars $>5''$ away (applying $g - i$ differential chromatic refraction, quasar excluded) across all 70 point-like (\texttt{type} $= 6$) \texttt{Unresolved} quasars reduces $\sigma_{\mathrm{MAD},0}$ against our blind nuclei from $36.3\,\mathrm{mas}$ to $12.9\,\mathrm{mas}$, reaching the single-epoch SDSS centroiding floor. Across all five point-like unresolved quasars displaced by $>13\,\mathrm{mas}$ ($24\text{--}44\,\mathrm{mas}$ in $2000\text{--}2005$), the 10 SDSS and \GaiaTube{} offset components correlate at $r = 0.970$ ($p = 3.5 \times 10^{-6}$), including a 2005 SDSS offset of $(+6.5 \pm 8.0, +36.4 \pm 7.5)\,\mathrm{mas}$ for 3C 287 that rules out proper motion of a superluminal optical jet knot over a $15\,\mathrm{yr}$ baseline.

\subsection{ZTF Flare Tracking and 1D Scan-Angle Photometric Diagnostics}
\label{subsec:ztf}

\begin{figure*}[t!]
\centering
\includegraphics[width=\textwidth]{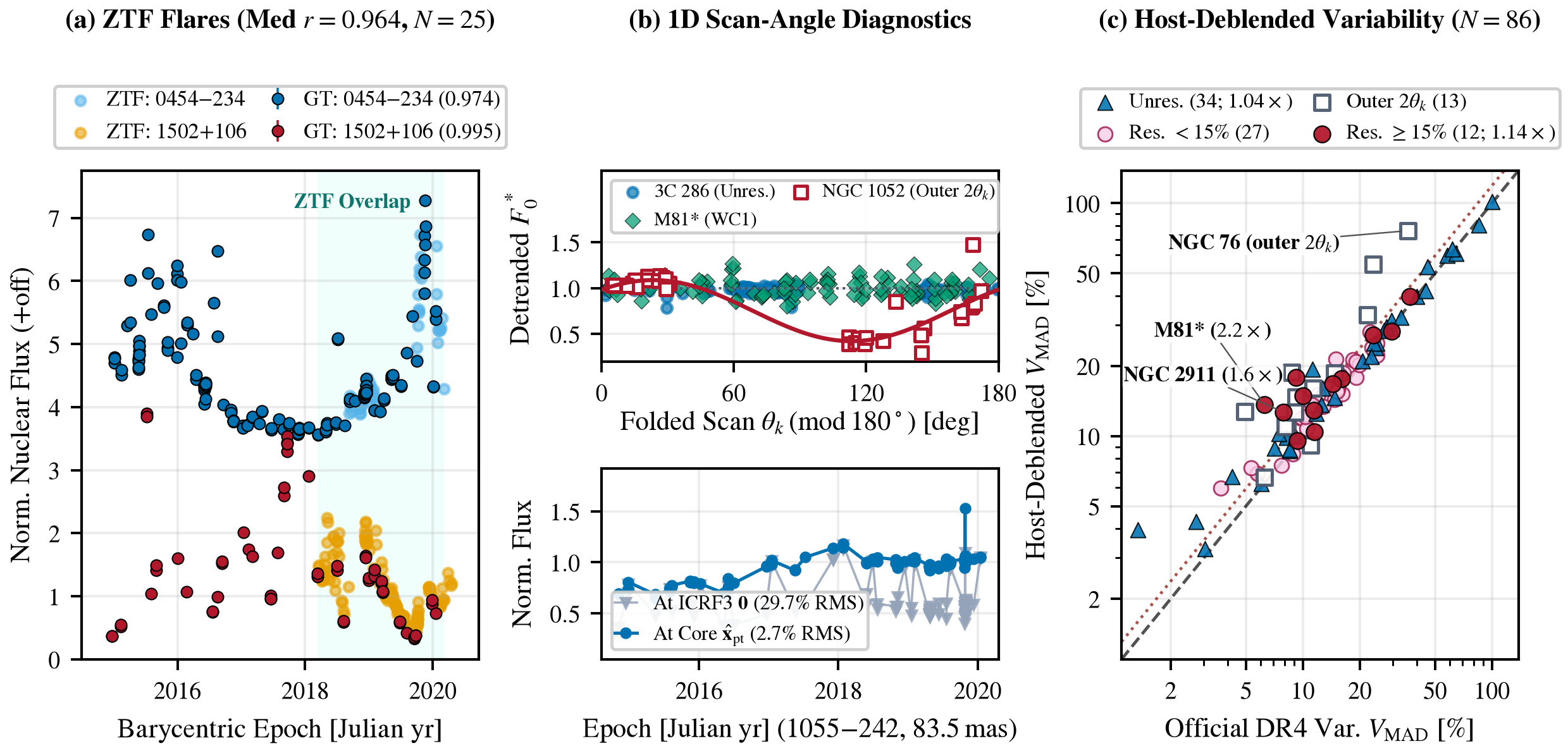}
\caption{Host-deblended time-domain nuclear photometry and 1D scan-angle diagnostics. (a) Normalized \GaiaTube{} nuclear light curves $F_0^*(t_k)$ versus ZTF DR22 $r$-band monitoring for flaring blazars PKS 0454$-$234 ($r = 0.974$, shifted vertically by $+3.25$) and PKS 1502+106 ($r = 0.995$; sample median $r = 0.964$ across $N = 25$ variable quasars). (b) Top: Legendre-detrended normalized $F_0^*(t_k)$ versus folded scan angle $\theta_k \bmod 180^\circ$, contrasting flat scan-angle response on unresolved 3C 286 ($p_{2\theta} = 0.95$) and Window Class 1 compact host M81* ($p_{2\theta} = 0.80$) against residual $180^\circ$-periodic ($2\theta_k$) outer-window truncation in extended Window Class 2 galaxy NGC 1052 ($R^2_{2\theta} = 0.88$, $p_{2\theta} = 4.1 \times 10^{-8}$). Bottom: centering 1D extraction on our blind optical core $\hat{\bm{x}}_{\mathrm{pt}}$ eliminates the $\sim 63\,\mathrm{d}$ precession-induced flux dropouts ($29.7\%$ RMS reduced to $2.7\%$ RMS) caused by anchoring photometry of $83.5\,\mathrm{mas}$-shifted quasar 1055$-$242 to ICRF3 $\bm{0}$. (c) Host-deblended versus official DR4 \texttt{epoch\_photometry} fractional variability $V_{\mathrm{MAD}}$ across $N = 86$ transit-matched quasars, preserving 1:1 parity on 34 unresolved cores ($r = 0.995$), recovering undiluted flare amplitudes across $2\theta_k$-clean resolved hosts ($p_{2\theta} \ge 0.01$; $1.14\times$ median at $f_{\mathrm{extra,tr}} \ge 15\%$, reaching $2.2\times$ in M81* and $1.6\times$ in NGC 2911; dotted line shows the $1.19\times$ $2\theta_k$-detrended median across all 22 hosts), and flagging 13 outer-window $2\theta_k$-modulated galaxies ($p_{2\theta} < 0.01$, open squares).}
\label{fig:timedomain}
\end{figure*}

To evaluate time-domain radiometric fidelity, we compare host-deblended nuclear light curves $F_0^*(t_k)$ (Equation~\ref{eq:schur}) against ZTF DR22 ground-based monitoring \citep{Bellm2019_ztf} and official \textit{Gaia} DR4 1D \texttt{epoch\_photometry} (\texttt{g\_flux}), measuring fractional variability via median-centered scaled MAD $V_{\mathrm{MAD}} \equiv 1.4826\,\mathrm{med}|F - \mathrm{med}(F)| / \mathrm{med}(F)$ (Figure~\ref{fig:timedomain}). ZTF DR22 detects 198 of the 204 sample quasars at $\delta > -30^\circ$ ($97.1\%$ with $\ge 10$ epochs) in $r$ band (supplemented by median-normalized $g$ band when fewer than eight $r$ epochs overlap). Across all 25 strongly variable quasars during the $2018.2\text{--}2020.1$ \textit{Gaia}--ZTF overlap ($\ge 6$ epochs matched within $\pm 3\,\mathrm{d}$ and ZTF RMS $\ge 15\%$), $F_0^*(t_k)$ tracks ground-based flares at a median Pearson correlation of $r = 0.964$ ($20/25$ at $r \ge 0.80$; $15/25$ at $r \ge 0.90$; Figure~\ref{fig:timedomain}(a)). High correlation spans luminous blazars \object{PKS 1502+106} ($r = 0.995$) and \object[PKS 0454-234]{PKS 0454$-$234} ($r = 0.974$) down to $G > 19.3$ quasars 2018+295 ($r = 0.983$) and \object[ICRF J024224.2+174258]{0239+175} ($r = 0.961$), while weakly variable spectrophotometric standard \object{3C 286} stays stable at $2\%\text{--}3\%$ RMS in both surveys.

Comparing $F_0^*(t_k)$ against official DR4 1D \texttt{epoch\_photometry} across an 86-quasar transit-matched audit set (all 52 \texttt{Resolved} systems with published transit-matched \texttt{epoch\_photometry} plus 34 \texttt{Unresolved} comparison quasars; Figure~\ref{fig:timedomain}(b,c))---paired with a visit-clustered ($\Delta t \le 1.5\,\mathrm{d}$, axial $\Delta\theta \le 10^\circ$), degree-$\le\!4$ Legendre-detrended partial-$F$ test for $(\cos 2\theta_k, \sin 2\theta_k)$ scan-angle modulation---establishes three 1D radiometric properties:
\begin{enumerate}
\item \textit{Unbiased radiometry on unresolved nuclei}: Across the 34 \texttt{Unresolved} quasars, deblended and official DR4 fluxes track each other with median epoch correlation $r = 0.970$ and zero significant $2\theta_k$ modulation ($0/34$ at $p_{2\theta} < 0.01$, and $0/25$ among our ZTF variable benchmarks), locking fractional variability $V_{\mathrm{MAD}}$ onto 1:1 parity ($r = 0.995$, median ratio $1.04\times$, spanning down to $V_{\mathrm{MAD}} = 1.34\%$ on \object[ICRF J025927.0-001959]{0256$-$005}).
\item \textit{Flare undilution and outer-window $2\theta_k$ diagnostics in resolved hosts}: Across the 12 $2\theta_k$-clean ($p_{2\theta} \ge 0.01$) \texttt{Resolved} hosts with $f_{\mathrm{extra,tr}} \ge 15\%$, subtracting $A_k I_{\mathrm{extra}}^*$ directly restores undiluted nuclear variability $V_{\mathrm{MAD}}$ in $10/12$ systems by a median factor of $1.14\times$---reaching $1.6\times$ ($7.9\%$ to $12.7\%$) in NGC 2911 and $2.2\times$ ($6.3\%$ to $13.7\%$, matching ZTF's $13.2\%$ RMS; $p_{2\theta} = 0.80$) in Window Class 1 host M81* (Figure~\ref{fig:timedomain}(b,c)). Conversely, when an elongated galaxy extends beyond the $\pm 0.\!\!''35$ Window Class 2 AL edges ($10/22$ hosts at $f_{\mathrm{extra,tr}} \ge 15\%$ and $3/30$ at $<15\%$ triggering $p_{2\theta} < 0.01$, including NGC 1052 at $R^2_{2\theta} = 0.88$, $p_{2\theta} = 4.1 \times 10^{-8}$, and NGC 76 at $R^2_{2\theta} = 0.98$, $p_{2\theta} = 1.4 \times 10^{-7}$), scans perpendicular to the major axis compress $2.\!\!''12$ AC galaxy light onto $w \approx 0$ while parallel scans suffer AL truncation and edge-background over-subtraction. Although $W_{\mathrm{proj},k}\bm{\psi}_k = \bm{0}$ shields the 2D map $I_{\mathrm{extra}}^*$ from this nuclear-collinear flux, shared outer-window $2\theta_k$ modulation persists in 1D light curves; projecting out $(\cos 2\theta_k, \sin 2\theta_k)$ yields a $1.19\times$ median nuclear-to-window variability undilution ($18/22 > 1$) across all 22 hosts.
\item \textit{Avoidance of $\sim 63\,\mathrm{d}$ precession dropouts}: Extracting 1D LSF photometry around an external offset radio coordinate miscenters the LSF whenever $\theta_k$ aligns with the radio--optical offset vector, inducing $\sim 63\,\mathrm{d}$ spin-precession dropouts ($29.7\%$ spurious RMS on $83.5\,\mathrm{mas}$-displaced quasar \object[ICRF J105755.4-243348]{1055$-$242}; Figure~\ref{fig:timedomain}(b), bottom). Centering on our blind optical nucleus $\hat{\bm{x}}_{\mathrm{pt}}$ stabilizes its light curve to $2.7\%$ RMS.
\end{enumerate}

\section{Astrophysical Implications and Survey-Era Infrastructure}
\label{sec:discussion}

With blind nuclear localization, 2D morphology, and host-deblended light curves validated across \textit{HST}, SDSS, and ZTF without radio input, we now reference our purely optical solutions to withheld VLBI measurements and examine their broader role in upcoming time-domain and space-imaging surveys.

\subsection{Two Physical Regimes of Radio--Optical Offsets and Parsec-Scale Jet Alignment}
\label{subsec:vlbi_physics}

\begin{figure*}[t!]
\centering
\includegraphics[width=\textwidth]{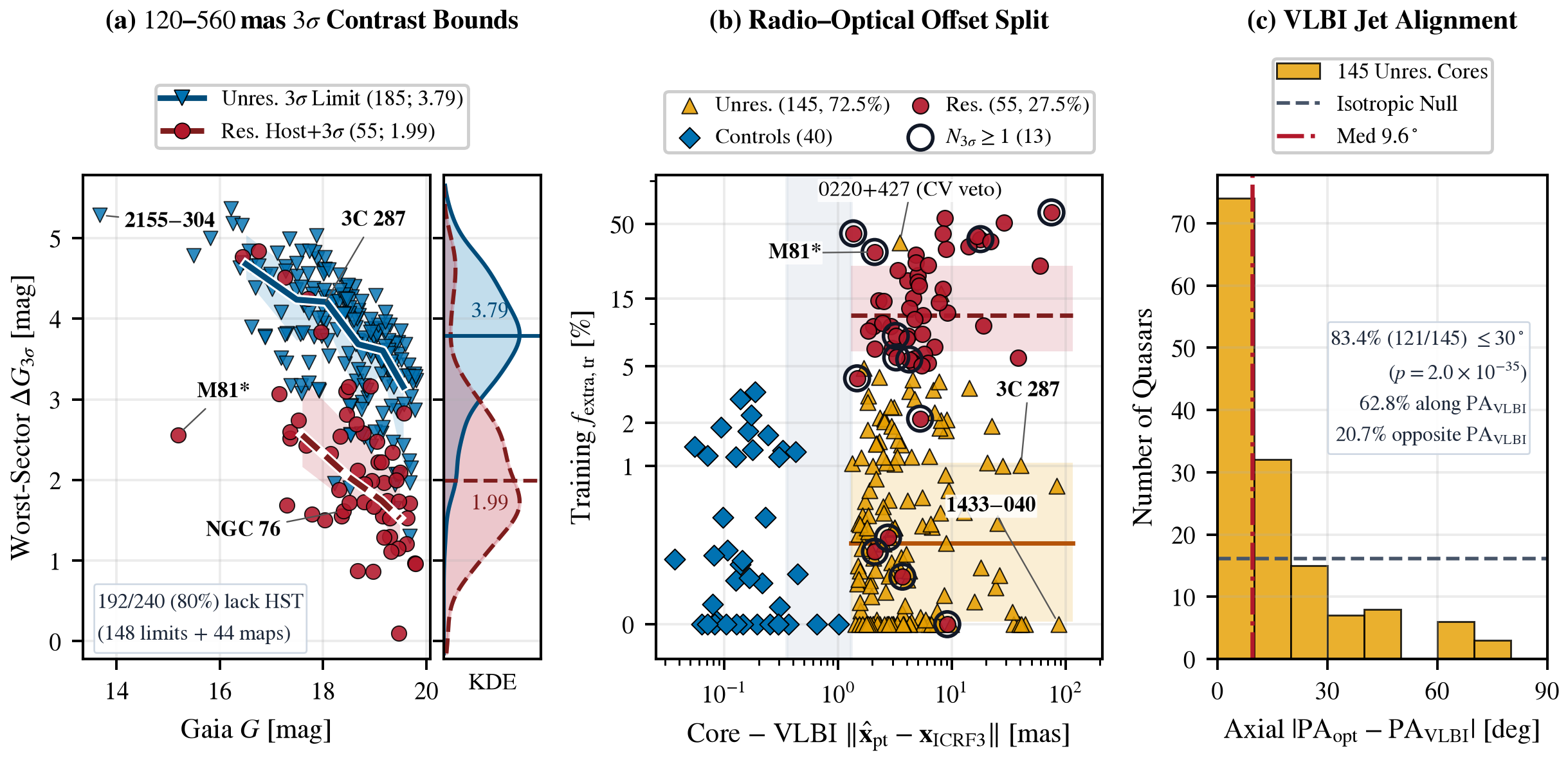}
\caption{Sub-arcsecond $3\sigma$ contrast census and post-fit parsec-scale VLBI diagnosis across all 240 ICRF3 quasars. (a) Worst-sector $0.\!\!''12\text{--}0.\!\!''56$ ($120\text{--}560\,\mathrm{mas}$) $3\sigma$ contrast bound $\Delta G_{3\sigma}$ versus \textit{Gaia} $G$ and marginal densities across 185 unresolved quasars ($3\sigma$ upper limits, median $3.79\,\mathrm{mag}$) and 55 resolved systems (host $+3\sigma$ bounds, median $1.99\,\mathrm{mag}$; curves and bands show magnitude-binned medians and interquartile ranges), delivering sub-arcsecond constraints for all 192 sample quasars ($80.0\%$) lacking archival \textit{HST} observations ($148$ upper limits and $44$ resolved maps). (b) Training off-core flux fraction $f_{\mathrm{extra,tr}}$ versus post-fit optical--VLBI offset $\|\hat{\bm{x}}_{\mathrm{pt}} - \bm{x}_{\mathrm{ICRF3}}\|$ (vertical gray band: $0.35\text{--}1.5\,\mathrm{mas}$ catalog selection gap; dark outer rings: $N_{3\sigma} \ge 1$), separating 40 controls and 145 displaced unresolved nuclei ($72.5\%$, sample median $0.5\%$; held-out cross-validation vetoes noisy training overfit on faint blazar 0220+427) from 55 resolved systems ($27.5\%$, sample median $11.4\%$; horizontal lines and shaded bands show sample medians and interquartile ranges). (c) Post-fit acute axial alignment $|\mathrm{PA}_{\mathrm{opt}} - \mathrm{PA}_{\mathrm{VLBI}}|$ between pure-optical core displacements and withheld parsec-scale VLBI radio-jet directions \citep{Plavin2022} across the 145 displaced unresolved nuclei ($9.\!\!^\circ6$ median; $83.4\%$ within $30^\circ$, $p = 2.0 \times 10^{-35}$), splitting aligned vectors into parallel ($\Delta\mathrm{PA}_{\mathrm{vec}} \le 30^\circ$, $62.8\%$, nominally downstream) and anti-parallel ($\Delta\mathrm{PA}_{\mathrm{vec}} \ge 150^\circ$, $20.7\%$, nominally upstream) orientations relative to cataloged $\mathrm{PA}_{\mathrm{VLBI}}$.}
\label{fig:census}
\end{figure*}

Referencing our purely optical reconstructions post-fit to withheld ICRF3 VLBI coordinates cleanly separates the physical mechanisms producing milliarcsecond radio--optical offsets across $13.67 \le G \le 19.80$ (Figure~\ref{fig:census}; Table~\ref{tab:catalog}). All 40 Defining controls lie within $0.04\text{--}1.01\,\mathrm{mas}$ of their VLBI cores with median $f_{\mathrm{extra,tr}} = 0.3\%$ and deep $0.\!\!''12\text{--}0.\!\!''56$ $3\sigma$ contrast limits (median $\Delta G_{3\sigma} = 3.83\,\mathrm{mag}$). Across our 200-quasar offset sample ($\sigma_{\mathrm{off}} \ge 3.5$, probing radio-loud offset-selected quasars rather than unselected AGN populations), nearly three-quarters---$145$ of $200$ ($72.5\%$, $95\%$ interval $[65.8\%, 78.6\%]$; photon-weighted $71.0\%$)---are optically \texttt{Unresolved} point nuclei. These 145 nuclei exhibit median $f_{\mathrm{extra,tr}} = 0.5\%$ across $1.3\text{--}87.1\,\mathrm{mas}$ VLBI displacements and are separated from Defining controls in Figure~\ref{fig:census}(b) solely by the $0.35\text{--}1.5\,\mathrm{mas}$ sample-definition gap. Every one of these 145 displaced nuclei satisfies stringent sub-arcsecond $3\sigma$ upper limits (median $\Delta G_{3\sigma} = 3.73\,\mathrm{mag}$, or $3.79\,\mathrm{mag}$ across all 185 unresolved quasars; e.g., 3C 286, 0805+046, 3C 287, 0429+415, and \object[ICRF J143539.9-041455]{1433$-$040}; Figure~\ref{fig:census}(a)). Because any asymmetric $0.\!\!''12\text{--}0.\!\!''56$ emission bright enough to pull a $58.9\,\mathrm{mas}$-pixel photocenter by $5\text{--}87\,\mathrm{mas}$ would violate $\Delta G_{3\sigma} \approx 3.7\,\mathrm{mag}$ across multiple scan orientations, resolved sub-arcsecond host pull is ruled out as the driver of their offsets.

Comparing our pure-optical displacement vectors $\hat{\bm{x}}_{\mathrm{pt}} - \bm{x}_{\mathrm{ICRF3}}$ against withheld archival VLBI parsec-scale jet position angles \citep{Plavin2022} provides an independent astrophysical confirmation of parsec-scale disk--jet structure (Figure~\ref{fig:census}(c)). Across the 145 displaced \texttt{Unresolved} nuclei, acute axial misalignment $|\mathrm{PA}_{\mathrm{opt}} - \mathrm{PA}_{\mathrm{VLBI}}|$ exhibits a median of $9.\!\!^\circ6$, with $106/145$ ($73.1\%$, $95\%$ interval $[65.1\%, 80.1\%]$) aligned within $20^\circ$ and $121/145$ ($83.4\%$, $95\%$ interval $[76.4\%, 89.1\%]$) aligned within $30^\circ$ of the parsec-scale jet axis---overwhelmingly rejecting the $33.3\%$ isotropic expectation (one-sided binomial $p = 2.0 \times 10^{-35}$). Relative to cataloged $\mathrm{PA}_{\mathrm{VLBI}}$, $91/145$ ($62.8\%$) point within $30^\circ$ along the nominal jet vector ($\Delta\mathrm{PA}_{\mathrm{vec}} \le 30^\circ$), predominantly tracing bright optical synchrotron jet emission or synchrotron-opacity core shifts downstream of the radio base \citep{Kovalev2017,Plavin2019}, whereas $30/145$ ($20.7\%$) point within $30^\circ$ opposite $\mathrm{PA}_{\mathrm{VLBI}}$ ($\Delta\mathrm{PA}_{\mathrm{vec}} \ge 150^\circ$; e.g., 1055$-$242 and 3C 286), where the optical accretion disk lies upstream of an opacity- or knot-shifted VLBI reference point. Moreover, when a downstream radio hotspot outshines a dim radio core strongly enough to flip automated brightness-temperature jet directions by $180^\circ$ \citep{Popkov2025}---as in 3C 287 ($\mathrm{PA}_{\mathrm{opt}} = 10.\!\!^\circ4$ versus catalog $\mathrm{PA}_{\mathrm{VLBI}} = 31^\circ$; \citealt{Titov2022,Frey2025})---an intrinsically upstream optical disk enters the nominal $\Delta\mathrm{PA}_{\mathrm{vec}} \le 30^\circ$ bin while remaining tightly aligned with the jet axis. Identifying these point-like jet-shifted cores versus extended hosts purely optically provides a direct physical filter for maintaining celestial reference frame stability between Gaia-CRF4 and ICRF3 \citep{Hernandez2026,Xu2026_crf,Wu2026_stability}.

The remaining $55$ offset quasars ($27.5\%$; median $f_{\mathrm{extra,tr}} = 11.4\%$, median worst-sector bound $1.99\,\mathrm{mag}$) harbor resolved sub-arcsecond optical structure ($0.\!\!''05\text{--}0.\!\!''9$) from stellar cusps, dust lanes, narrow-line ionization cones, or secondary companions that pull single-source optical centroids by up to $3.3\,\mathrm{mas}$ and dilute 1D catalog flares (and may coexist with parsec-scale nuclear shifts). Prominent examples span M81* \citep{Bietenholz2000}---where eight positive $3\sigma$ sectors resolve its $<4.5\,\mathrm{pc}$ ($<0.\!\!''25$) circumnuclear cusp alongside a $2.1\,\mathrm{mas}$ nuclear offset---and the torus-obscured nucleus and dusty ionization cone of NGC 1052 \citep{Kameno2001} to archival-\textit{HST}-blank hosts such as NGC 76 ($G = 18.39$, $f_{\mathrm{extra,tr}} = 54.9\%$, flux-weighted off-core radius $\sim 105\,\mathrm{mas}$).

\subsection{All-Sky Forward-Deblending Infrastructure for \textit{Gaia}, Rubin/LSST, and Roman}
\label{subsec:surveys}

Because \GaiaTube{} requires no radio priors and runs from raw \textit{Gaia} scans and field stars alone, its applicability extends well beyond celestial-reference-frame quasars to general extragalactic time-domain and multi-facility survey science:
\begin{enumerate}
\item \textit{Sub-arcsecond spatial priors and undiluted baselines for Rubin/LSST}: Ground-based PSF and difference-imaging pipelines in ZTF and Rubin/LSST \citep{Ivezic2019} blend stationary sub-arcsecond host cusps ($0.\!\!''05\text{--}0.\!\!''8$) into the nuclear point source, damping fractional variability amplitudes by the $1.14\times\text{--}1.19\times$ median factor (up to $2.2\times$ in M81*) measured in Figure~\ref{fig:timedomain}(c) and biasing AGN structure-function slopes and continuum reverberation lags. \GaiaTube{} delivers sub-arcsecond optical constraints for all $192$ sample quasars ($80.0\%$) lacking archival \textit{HST} coverage ($148$ deep $3\sigma$ upper limits and $44$ resolved 2D maps; Figure~\ref{fig:census}(a)) and processes all 3,382 official-map-blank ICRF3 counterparts from pre-fetched bundles in $<4\,\mathrm{hr}$ on four modern GPUs. Applied across \textit{Gaia} DR4 ($5.5\,\mathrm{yr}$) and upcoming DR5 ($\sim 10.5\,\mathrm{yr}$), it supplies an all-sky $G \lesssim 20$ sub-arcsecond host-flux prior and decade-long deblended baseline anchoring Rubin/LSST light curves.
\item \textit{Direct 2D tomography of dual-AGN and lensed-quasar candidates}: Existing \textit{Gaia} varstrometry and catalog-excess-noise techniques \citep{Hwang2020,Chen2022,Lemon2023} infer sub-arcsecond multiplicity indirectly from scalar \texttt{RUWE} or photocenter jitter, which can be mimicked by static asymmetric hosts or $2\theta_k$ window leakage. \GaiaTube{} directly separates static $40\text{--}65\,\mathrm{mas}$ secondary components ($I_p^*$) and extended hosts ($\mathcal{K}_0\tilde{I}_e^*$) from nuclear flares $F_0^*(t_k)$ while certifying directional completeness via $\Delta G_{3\sigma,m}$, complementing parametric binary-mixture models \citep{Shahaf2026}.
\item \textit{Multi-wavelength synergy with Roman space imaging}: Within the High-Latitude Wide-Area and Time-Domain footprints of the Nancy Grace Roman Space Telescope ($0.\!\!''11\,\mathrm{pix}^{-1}$ near-infrared Wide Field Instrument; \citealt{Spergel2015,Akeson2019}), pairing \textit{Gaia}'s $40\text{--}65\,\mathrm{mas}$ optical AL resolution and 66-to-126-month optical light curves with Roman's deep 2D near-infrared imaging breaks dust-attenuation versus stellar-population degeneracies across sub-kiloparsec AGN environments; outside Roman's survey area, \textit{Gaia} 1D tomography provides the primary all-sky sub-arcsecond optical layer.
\end{enumerate}

\subsection{Methodological Scope Boundaries}
\label{subsec:limitations}

Four physical boundaries govern interpretation of \GaiaTube{} reconstructions and motivate targeted extensions:
\begin{enumerate}
\item \textit{Inner coronagraphic blind hole ($\lesssim 35\text{--}76\,\mathrm{mas}$)}: Where off-axis Schur sensitivity drops below $S(\bm{\xi}) \approx 0.27$ inside $\|\bm{\xi}\|_2 \lesssim 35\text{--}40\,\mathrm{mas}$ ($0.6\text{--}0.7$ AL pix; Figure~\ref{fig:benchmarks}(b,d)), static off-core emission becomes mathematically collinear with a sub-pixel shift of $\hat{\bm{x}}_{\mathrm{pt}}$, so parsec-scale jet knots within $\lesssim 35\,\mathrm{mas}$ register as displaced \texttt{Unresolved} cores. Out to the $50\%$ coronagraphic throughput radius ($r_{1/2} \approx 76\,\mathrm{mas}$), centrally concentrated continuous hosts likewise lose inner minor-axis light into $F_0^*(t_k)$, rendering $f_{\mathrm{extra}}$ a conservative lower bound and shaping protruding major-axis ends into symmetric off-core lobes without implying a physical central cavity.
\item \textit{Broadband chromatic LSF floor}: Because AF readouts integrate a single broad passband ($G$, $330\text{--}1050\,\mathrm{nm}$), emission-line versus stellar-continuum LSF wing differences introduce a $\sim 1\%\text{--}3\%$ off-core flux floor on bright quasars (empirically bounded below $f_{\mathrm{extra,tr}} = 5\%$ by our 40 Defining controls). Incorporating contemporaneously published DR4 BP/RP low-resolution spectra to synthesize SED-weighted chromatic LSFs will further tighten this floor in future work.
\item \textit{Single-variable-core projection}: Equation~(\ref{eq:schur}) projects out arbitrary flares of one dominant nucleus at $\hat{\bm{x}}_{\mathrm{pt}}$ while treating $I_{\mathrm{extra}}(\bm{\xi})$ as static over 66 months. Systems harboring two comparably variable, well-separated nuclei ($\gtrsim 65\,\mathrm{mas}$, such as wide-separation lensed quasar images or dual flaring AGNs) require a rank-2 two-core Schur projection rather than a static secondary component.
\item \textit{Outer-window $2\theta_k$ truncation on extended galaxies}: When a host galaxy extends beyond the $\pm 0.\!\!''35\text{--}0.\!\!''53$ AL window edges ($13/52$ DR4-matched resolved hosts at $p_{2\theta} < 0.01$, such as NGC 1052 and NGC 76), $W_{\mathrm{proj},k}\bm{\psi}_k = \bm{0}$ protects the 2D map $I_{\mathrm{extra}}^*$, whereas AL truncation and edge-background over-subtraction leave residual $2\theta_k$ modulation in 1D light curves requiring harmonic $2\theta_k$ detrending or joint coupling to wide-field Sky Mapper (\texttt{SM}) and ground-based profiles.
\end{enumerate}

\section{Summary and Conclusions}
\label{sec:conclusions}

We have developed and validated \GaiaTube{}, a purely optical, parameter-frozen \texttt{FP64} convex forward-modeling framework that reconstructs sub-arcsecond 2D optical morphology, directional $3\sigma$ missing-wedge contrast bounds, and host-deblended nuclear light curves of variable quasars directly from \textit{Gaia} DR4 1D scans and nearby field stars. Applying \GaiaTube{} to 240 official-map-blank ICRF3 quasars ($13.67 \le G \le 19.80$; 40 Defining controls and 200 radio--optical offset quasars) while withholding VLBI data as an external post-fit benchmark yields five main conclusions:
\begin{enumerate}
\item \textit{Sub-pixel spatial fidelity and zero control false positives}: Real-photon onboard 2D-to-1D collapse on binary GJ 1005 reproduces native 2D space imaging to $8.1\,\mathrm{mas}$ and $2.\!\!^\circ1$, synthetic 1D injections super-resolve $40\,\mathrm{mas}$ ($0.68$ AL pix) pairs at $G = 17.5$ and $65\,\mathrm{mas}$ pairs to $G = 18.8$, non-parametric tomography outperforms exponential-disk models across $5/5$ splits on asymmetric/cuspy hosts, and all 40 Defining controls stay unresolved ($0.0\%$ null-trial false-positive rate; one-sided $95\%$ upper bound $< 7.2\%$).
\item \textit{Sub-milliarcsecond internal and star-tied external optical astrometry}: Blind 1D nuclear positions match official \textit{Gaia} DR4 coordinates to $\sigma_{\mathrm{MAD},0} = 0.093\,\mathrm{mas}$ across 185 unresolved quasars (versus $5.9\times$ larger 90th-percentile host pull in 55 resolved systems), match unsaturated modern-camera \textit{HST} positions ($N = 5$) to a $3.6\,\mathrm{mas}$ median separation ($1.1\,\mathrm{mas}$ on 3C 287), and correlate with 15-yr star-anchored SDSS DR18 offsets $>13\,\mathrm{mas}$ at $r = 0.970$.
\item \textit{Zero-overlap \textit{HST} and SDSS morphological confirmation}: Archival \textit{HST} ePSF subtraction across 12 unsaturated benchmarks separates \texttt{Unresolved} ($1.8\%\text{--}14.2\%$) from \texttt{Resolved} ($34.9\%\text{--}82.3\%$) quasars with zero overlap ($p = 1.3 \times 10^{-3}$), while SDSS flags $95.0\%$ ($19/20$) of \texttt{Resolved} systems as galaxies versus $12.5\%$ ($10/80$) of \texttt{Unresolved} systems ($p = 2.7 \times 10^{-12}$).
\item \textit{Host-deblended nuclear light curves and 1D window diagnostics}: Rank-1 Schur projection tracks ZTF DR22 flares at a median Pearson $r = 0.964$ ($N = 25$; $0/25$ at $p_{2\theta} < 0.01$) while preserving 1:1 variability parity on unresolved cores ($r = 0.995$), undiluting nuclear variability in $2\theta_k$-clean resolved hosts ($1.14\times$ median, $1.19\times$ across all 22 hosts after $2\theta_k$ detrending, and $2.2\times$ in M81*), diagnosing residual outer-window $2\theta_k$ truncation on extended galaxies, and eliminating $\sim 63\,\mathrm{d}$ precession dropouts.
\item \textit{Physical resolution of radio--optical offsets and all-sky survey legacy}: Post-fit comparison to VLBI separates our 200 offset quasars into 145 displaced unresolved nuclei ($72.5\%$, $95\%$ interval $[65.8\%, 78.6\%]$; photon-weighted $71.0\%$, median $\Delta G_{3\sigma} = 3.73\,\mathrm{mag}$) whose optical shifts align within $30^\circ$ of parsec-scale VLBI jets in $83.4\%$ ($121/145$) of cases ($9.\!\!^\circ6$ median axial misalignment, $p = 2.0 \times 10^{-35}$), and 55 resolved sub-arcsecond systems ($27.5\%$). Simultaneously, \GaiaTube{} delivers sub-arcsecond optical constraints for all 192 sample quasars without archival \textit{HST} data, providing scalable space-optical deblending infrastructure for \textit{Gaia} DR4/DR5, Rubin/LSST, and Roman surveys.
\end{enumerate}
Table~\ref{tab:catalog} is published in its entirety in AAS machine-readable format (\texttt{table1\_icrf3\_gaiatube\_240.mrt}); open-source \GaiaTube{} software, reconstructed FITS maps, and deblended light curves will be archived permanently on Zenodo and GitHub upon publication.

\begin{acknowledgments}
The author thanks Hui Li, Ruobing Dong, and Fan Zou for insightful discussions and constructive comments that improved this manuscript. This work was supported by the National Science Foundation under Cooperative Agreement 2421782 and the Simons Foundation grant MPS-AI-00010515 awarded to the NSF-Simons AI Institute for Cosmic Origins --- CosmicAI, \url{https://www.cosmicai.org/}. The author acknowledges the Texas Advanced Computing Center (TACC) at The University of Texas at Austin (\url{https://www.tacc.utexas.edu/}) for providing high-performance computing resources under allocation AST24021 (\textit{AI and Cosmic Origins}) that contributed to the research results reported within this paper. During the preparation of this work, the author used Google Antigravity (Gemini; complimentary academic access via Google Antigravity for Science, \url{https://antigravity.google/use-cases/science/}) under direct human supervision to assist with software engineering, workflow automation, and language editing; the author independently verified all mathematical derivations, code implementations, numerical results, and scientific interpretations and takes full responsibility for the content of this publication. This work has made use of data from the European Space Agency (ESA) mission \textit{Gaia} (\url{https://www.cosmos.esa.int/gaia}), processed by the \textit{Gaia} Data Processing and Analysis Consortium (DPAC); observations from the NASA/ESA \textit{Hubble Space Telescope} obtained from the Mikulski Archive for Space Telescopes (MAST) at the Space Telescope Science Institute; data from the Sloan Digital Sky Survey (SDSS DR18); and observations obtained with the Samuel Oschin 48-inch Telescope at the Palomar Observatory as part of the Zwicky Transient Facility (ZTF) project. The National Radio Astronomy Observatory is a facility of the National Science Foundation operated under cooperative agreement by Associated Universities, Inc.
\end{acknowledgments}

\facilities{Gaia, HST (ACS, WFC3, WFPC2), MAST, Sloan, PO:1.2m (ZTF)}
\software{\GaiaTube{} (archived on Zenodo and GitHub upon publication), \texttt{PyTorch} \citep{Paszke2019}, \texttt{Astropy} \citep{Astropy2022}}

\bibliography{references}{}
\bibliographystyle{aasjournalv7.1}

\end{document}